\documentclass[aps,prd,10pt,twocolumn,superscriptaddress,nofootinbib,longbibliography,floatfix]{revtex4-2}
\ifdefined\pdfmapfile
\pdfmapfile{+newtx.map}\pdfmapfile{+cm.map}\pdfmapfile{+symbols.map}
\fi
\usepackage[T1]{fontenc}
\usepackage[utf8]{inputenc}
\usepackage{microtype,amsmath,graphicx,booktabs,xcolor}
\usepackage{newtxtext,newtxmath}
\usepackage[colorlinks=true,linkcolor=blue,urlcolor=blue,citecolor=blue]{hyperref}
\newcommand{\Ztwo}{\mathbb Z_2}
\newcommand{\avg}[1]{\left\langle #1\right\rangle}
\newcommand{\ket}[1]{\lvert #1\rangle}
\newcommand{\bra}[1]{\langle #1\rvert}

\providecommand{\doi}[1]{\href{https://doi.org/#1}{doi:\nolinkurl{#1}}}
\newcommand{\heading}[1]{\subsubsection{#1}}

\newcommand{\fig}[3]{\begin{figure*}[tp]\centering\includegraphics[width=\textwidth,height=#2,keepaspectratio]{figures/#1.pdf}\caption{#3}\label{#1}\end{figure*}}

\InputIfFileExists{revision_date.tex}{}{}
\begin{document}

\title{Observing Loop dynamics and a crossover in string persistence in $2
+1$dimensional 80-site $\Ztwo$ gauge theory}

% Author list and affiliations to be supplied by the collaboration.

\author{Md. Osama Ali}
\affiliation{Department of Physics, Birla Institute of Technology and Science, Pilani, K K Birla Goa Campus, Zuarinagar, Sancoale, Goa 403726, India}

\author{Adithya A. Vasista}
\affiliation{Department of Physics, Birla Institute of Technology and Science, Pilani, Hyderabad Campus, Jawahar Nagar, Kapra Mandal, Medchal District, Telangana 500078, India}

\author{Krish Patel}
\affiliation{Department of Computer Science and Information Systems, Birla Institute of Technology and Science, Pilani, K K Birla Goa Campus, Zuarinagar, Sancoale, Goa 403726, India}

\author{Siddhant Kedia}
\affiliation{Department of Computer Science and Information Systems, Birla Institute of Technology and Science, Pilani, K K Birla Goa Campus, Zuarinagar, Sancoale, Goa 403726, India}

\author{Ritajit Majumdar}
\affiliation{IBM Research}

\author{Joana Fraxanet Morales}
\affiliation{IBM Research}

\author{Pedro Rivero}
\affiliation{IBM Research}

\author{Gargi Alavani Prabhu}
\affiliation{Department of Computer Science and Information Systems, Birla Institute of Technology and Science, Pilani, K K Birla Goa Campus, Zuarinagar, Sancoale, Goa 403726, India}

\author{Enrique Rico}
\affiliation{EHU Quantum Center and Department of Physical Chemistry, University of the Basque Country UPV/EHU, P.O. Box 644, 48080 Bilbao, Spain}
\affiliation{DIPC - Donostia International Physics Center, Paseo Manuel de Lardizabal 4, 20018 San Sebastián, Spain}
\affiliation{IKERBASQUE, Basque Foundation for Science, Plaza Euskadi 5, 48009 Bilbao, Spain}
\affiliation{European Organization for Nuclear Research (CERN),  Theoretical Physics Department, CH-1211 Geneva, Switzerland}

\author{Rudranil Basu}
\affiliation{Department of Physics, Birla Institute of Technology and Science, Pilani, K K Birla Goa Campus, Zuarinagar, Sancoale, Goa 403726, India}

\author{Indrakshi Raychowdhury}
\affiliation{Department of Physics, Birla Institute of Technology and Science, Pilani, K K Birla Goa Campus, Zuarinagar, Sancoale, Goa 403726, India}

\date{November 2026}
%\date{\revisiondate}

\begin{abstract}
We study the real-time dynamics of a pure $(2+1)$-dimensional $\Ztwo$ gauge theory on an 80-site square lattice using 63 superconducting qubits on an IBM quantum processing unit (QPU). The direct lattice contains 142 gauge links, while an exact solution of Gauss's law leaves 63 independent plaquette variables to be represented by the qubit register. Using the measured flux profiles, we demonstrate in our QPU experiment a finite-time crossover in string persistence between magnetic-to-electric coupling ratios $K/\Gamma=1$ and 2. Across this interval, the time-averaged loss of central flux overtakes the independent-spin value, while the contrast with the surrounding flux decreases. The scan over nine magnetic couplings connects the persistent string at weak coupling with its oscillatory relaxation at stronger coupling. The lower electric cost of bending a string helps explain its response relative to the surrounding bulk. In the loop quench, we find that the elementary-loop occupation reaches its first maximum before the total flux, revealing a change in the arrangement of flux as the electric energy continues to grow. We also study coupling ramps, for which the QPU measurements resolve the early central-link dynamics and matrix product states characterize the transverse broadening. To reconstruct these observables, we use depth-matched reference circuits and symmetry pooling to mitigate errors in two-spin and four-spin correlators. Comparisons with Pauli propagation and tensor networks connect the measurements to the dynamics of an extended gauge field.
\end{abstract}
\maketitle
\emph{Note added.} Almost all the quantum experiments reported in this manuscript, required for substantiating the main physics results including fixed-coupling QPU data for the loop dynamics and the crossover in string persistence, were completed by early October 2026, several weeks before Stelea \emph{et al.} reported a related experiment on arXiv~\cite{Stelea2026}. We carried out the separate coupling ramps on 13 and 14 November 2026 (UTC).

\section{Introduction}\label{sec:introduction}
Confinement gives rise to a familiar picture in which electric flux is concentrated into a string joining separated charges. The energy of this string grows with the separation of its endpoints~\cite{Wilson1974,KogutSusskind1975}. In two spatial dimensions, however, the string can also fluctuate in a direction transverse to its initial path. For a string prepared along a shortest path between two charges, Tian \emph{et al.} showed how the magnetic plaquette interaction allows the string to explore other paths through the plane even deep in the confined regime~\cite{TianPlaquette2025}. A plaquette flip can also create a closed loop in the surrounding field. Flux seen away from the initial path can therefore come from the motion of the string or from the formation of a new loop. Understanding this evolution requires measurements that retain the spatial arrangement of the flux as well as its total amount.

The pure $\Ztwo$ lattice gauge theory provides a minimal setting in which to follow these processes. Each link carries one of two electric-flux states, while Gauss's law joins occupied links into allowed paths. The magnetic interaction flips the flux around a plaquette, and its competition with the electric energy gives rise to confined and deconfined regimes~\cite{Wegner,Blote}. Tensor-network calculations have examined the structure and roughening of flux strings~\cite{DiMarcantonio}, while studies of the dual Ising model have found distinct regimes of domain-wall motion~\cite{Balducci2022,Pavesic2025}. Quench dynamics can also display ordering behaviour that differs from the equilibrium transition~\cite{Hashizume2022}. These results motivate a direct study of how loops and extended strings evolve together.

Real-time dynamics is a natural application of quantum computation, since a quantum register can represent and evolve a many-body state whose classical description becomes increasingly demanding as entanglement grows~\cite{Feynman1982,Banuls2020}. In a gauge theory, the local constraints offer an additional opportunity. Solving Gauss's law before the simulation can reduce the size of the register and simplify the interactions that need to be implemented~\cite{Raychowdhury2020,Yamamoto2021}. Early experiments explored dynamics and state preparation in the Schwinger model~\cite{Martinez2016,Klco2018,Kokail2019}, followed by 100-qubit vacuum preparation and 112-qubit hadron dynamics~\cite{Farrell,FarrellDynamics2024}. Cold-atom experiments have established local gauge interactions and large-scale gauge invariance~\cite{Schweizer2019,Mil2020,Yang2020}, and digital simulations have also addressed confinement with matter and non-Abelian fields~\cite{Mildenberger2025,Klco2020,Atas2021,Atas2023,Than2025,Ilcic2026}.

Beyond one spatial dimension, experiments have imaged strings and charges, observed string breaking, and implemented Abelian and non-Abelian plaquette dynamics~\cite{Cochran2025,GonzalezCuadra2025,Meth2025,Hayata2026}. On a trapped-ion quantum computer, Xu \emph{et al.} observed the formation of closed flux loops as well as string breaking accompanied by matter creation in a $\Ztwo$ theory with a tunable plaquette term~\cite{XuTrappedIon2026}. Using the same platform for a $\mathrm{U}(1)$ theory, Joshi \emph{et al.} observed string motion across the plane when they turned on the plaquette term and measured pair creation as the string broke~\cite{JoshiTrappedIon2026}. Recent superconducting studies follow strings in a $\Ztwo$ Higgs theory on up to 144 qubits and include explicit plaquette interactions on 63 qubits~\cite{Cobos2025,Stelea2026}. These advances complement quantum simulations of magnetic order, Hubbard systems and topological states~\cite{Bernien2017,Ebadi2021,Scholl2021,Mazurenko2017,Satzinger2021,Semeghini2021}. In the pure gauge theory considered here, we can isolate the interplay of magnetic loop creation and electric-string deformation within a fixed charge sector.

Our experiment represents a pure $\Ztwo$ theory on a square lattice of 80 sites and 142 links using 63 qubits. The reduction follows from solving the 79 independent Gauss-law constraints exactly and assigning one qubit to each plaquette degree of freedom. We prepare a flux-free configuration, a localized elementary loop and an extended string, and use these states to examine flux production and string persistence across nine magnetic couplings. From measurements on the quantum processing unit (QPU), we demonstrate a finite-time crossover in string persistence between $K/\Gamma=1$ and 2. At weak coupling, the initial string retains more central flux than independently evolving dual spins. Stronger coupling leads to greater loss and reduced contrast with the surrounding flux over the measured time window. The measurements retain both two-spin and four-spin correlations, so that the occupation of elementary loop perimeters can be studied alongside the total flux. A central part of the experiment is a symmetry-pooled form of operator decoherence renormalization. It uses depth-matched reference circuits and equivalent measurements to reconstruct the correlators that enter these observables~\cite{Farrell,Cai2023}. In this way, the 63-qubit experiment connects local loop production with the dynamics of an extended string on the 80-site lattice.

To interpret the measurements, we compare them with classical calculations of the same circuits. Tensor networks have resolved gauge-field phenomena in one and two spatial dimensions~\cite{Buyens2014,Pichler2016,Felser2020,Cataldi2024,Emonts2023,Magnifico2025}. In a $\Ztwo$ theory with dynamical matter, Borla \emph{et al.} studied how the string between two external charges breaks in the ground state~\cite{BorlaStringBreaking2025}. Following such strings after a quench, Xu \emph{et al.} found resonances at which matter is produced, as well as initial configurations from which shorter strings and detached flux loops form~\cite{XuStringBreaking2025}. Tensor networks have also been used for Hubbard calculations and large quantum-simulator benchmarks~\cite{Zheng2017,Kim2023,Tindall2024,Begusic2024,Patra2024,King2025,Tindall2026}. Our comparisons use Pauli propagation and two tensor-network representations. Section~\ref{sec:model} introduces the gauge theory, its exact encoding and the initial states. In Sec.~\ref{sec:essentials} we describe the QPU circuits, observables and error mitigation. The results are presented in Sec.~\ref{sec:results}, followed by a discussion and conclusions. Appendix~\ref{sec:methods} gives the computational and experimental methods, while Appendices~\ref{sec:additional} and \ref{sec:regimes} contain the complete comparisons and analytical limits.

\section{The Hamiltonian and the quench protocols}\label{sec:model}
\subsection{Electric flux and Gauss's law}\label{sec:real}
We begin with a square lattice of spacing $a$, whose links, vertices and plaquettes are labelled by $\ell$, $v$ and $p$, respectively. Each link has two electric-flux states, on which the Pauli operators $\sigma_\ell^x$, $\sigma_\ell^y$ and $\sigma_\ell^z$ act. In the electric basis, $\sigma_\ell^x=+1$ denotes an empty link and $\sigma_\ell^x=-1$ denotes a link carrying one unit of flux.

Let $\Gamma_\ell$ denote the electric coupling on link $\ell$, and $K(t)$ the magnetic coupling at time $t$. With $\hbar=1$ and $\partial p$ denoting the four links around plaquette $p$, the Hamiltonian takes the form~\cite{KogutSusskind1975}
\begin{equation}
\begin{aligned}
 H(t)&=-\sum_\ell\Gamma_\ell\sigma_\ell^x-K(t)\sum_p B_p,\\
 B_p&=\prod_{\ell\in\partial p}\sigma_\ell^z.
\end{aligned}
 \label{eq:real}
\end{equation}
An occupied link has an electric-energy cost $2\Gamma_\ell$. The magnetic plaquette operator $B_p$ reverses the occupation of all four links around $p$, and thereby creates, removes or rearranges a loop of flux.

The allowed flux configurations are selected by Gauss's law. If $A_v$ is the product of the electric operators on the links meeting at vertex $v$, and $q_v=\pm1$ specifies the static-charge sector, physical states obey
\begin{equation}
A_v=\prod_{\ell\ni v}\sigma_\ell^x,\qquad
 A_v\ket{\psi}=q_v\ket{\psi},\quad q_v=\pm1.
 \label{eq:gauss}
\end{equation}
At a vertex with $q_v=+1$, an even number of incident links carries flux. A vertex with $q_v=-1$ instead represents a static charge. These conditions are preserved by every term in the Hamiltonian.

\subsection{Exact encoding and lattice geometry}\label{sec:duality}
For the experiment we use a $10\times8$ square lattice, which we call the direct lattice. It has $N_v=80$ vertices and $N_\ell=142$ links. On a connected open patch, the product of all Gauss-law operators imposes a compatibility condition on the charges, leaving $N_v-1$ independent constraints. The number $N_q$ of independent binary variables in a compatible sector is therefore
\begin{equation}
 N_q=N_\ell-(N_v-1)=142-79=63.
 \label{eq:encodingcount}
\end{equation}
The physical Hilbert space of the chosen sector has dimension $2^{63}$. Thus, while a direct assignment of a qubit to every link would use 142 qubits, solving the constraints allows the complete sector to be represented with 63.

An explicit realization of this reduction is obtained by placing a dual spin $\tau_p$ at the centre of each plaquette~\cite{Wegner,Yamamoto2021}. For a link shared by plaquettes $p$ and $q$, let $\eta_\ell$ be a fixed sign chosen consistently with the charges. The link operator and the magnetic plaquette operator are then represented by
\begin{equation}
\begin{aligned}
 \sigma_\ell^x&=\eta_\ell\tau_p^z\tau_q^z,& B_p&=\tau_p^x,\\
 \prod_{\ell\ni v}\eta_\ell&=q_v.
\end{aligned}
 \label{eq:dualmap}
\end{equation}
In our experiment we choose $\eta_\ell=1$ on every link and fix the exterior dual-spin value to $+1$. For a perimeter link, which has one adjacent plaquette $p$, this gives $\sigma_\ell^x=\tau_p^z$. The resulting sector has $q_v=+1$ at all 80 vertices. Within the lattice, neighbouring dual spins of opposite sign mark an occupied link. Flipping a dual spin therefore changes the flux around its plaquette, as illustrated in Fig.~\ref{fig01_lattices}(a).

The 63 plaquettes form a $9\times7$ dual rectangle. We selected this patch on the IBM Nighthawk QPU, \texttt{ibm\_phoenix}, as the largest rectangular patch identified while avoiding the poorest-performing qubits. Neighbouring qubits represent the 110 internal links of the direct lattice, and the remaining 32 links lie on its perimeter. We assign an electric coupling $\Gamma>0$ to internal links and set the perimeter couplings to zero. The perimeter links complete the boundary sector at zero electric cost. The Hamiltonian implemented on the dual spins is
\begin{equation}
 H_{\rm dual}(t)=-K(t)\sum_{p=1}^{63}\tau_p^x
 -\Gamma\sum_{\langle pq\rangle}\tau_p^z\tau_q^z,
 \label{eq:dualH}
\end{equation}
The sum over $\langle pq\rangle$ runs over the 110 neighbouring dual pairs. The mapping has turned the four-link magnetic interaction into a single-spin term, while the electric interaction connects neighbouring qubits on the QPU. In the following we quote couplings as $K/\Gamma$ and times as $\Gamma t$. Flux sums refer to the internal links.

\fig{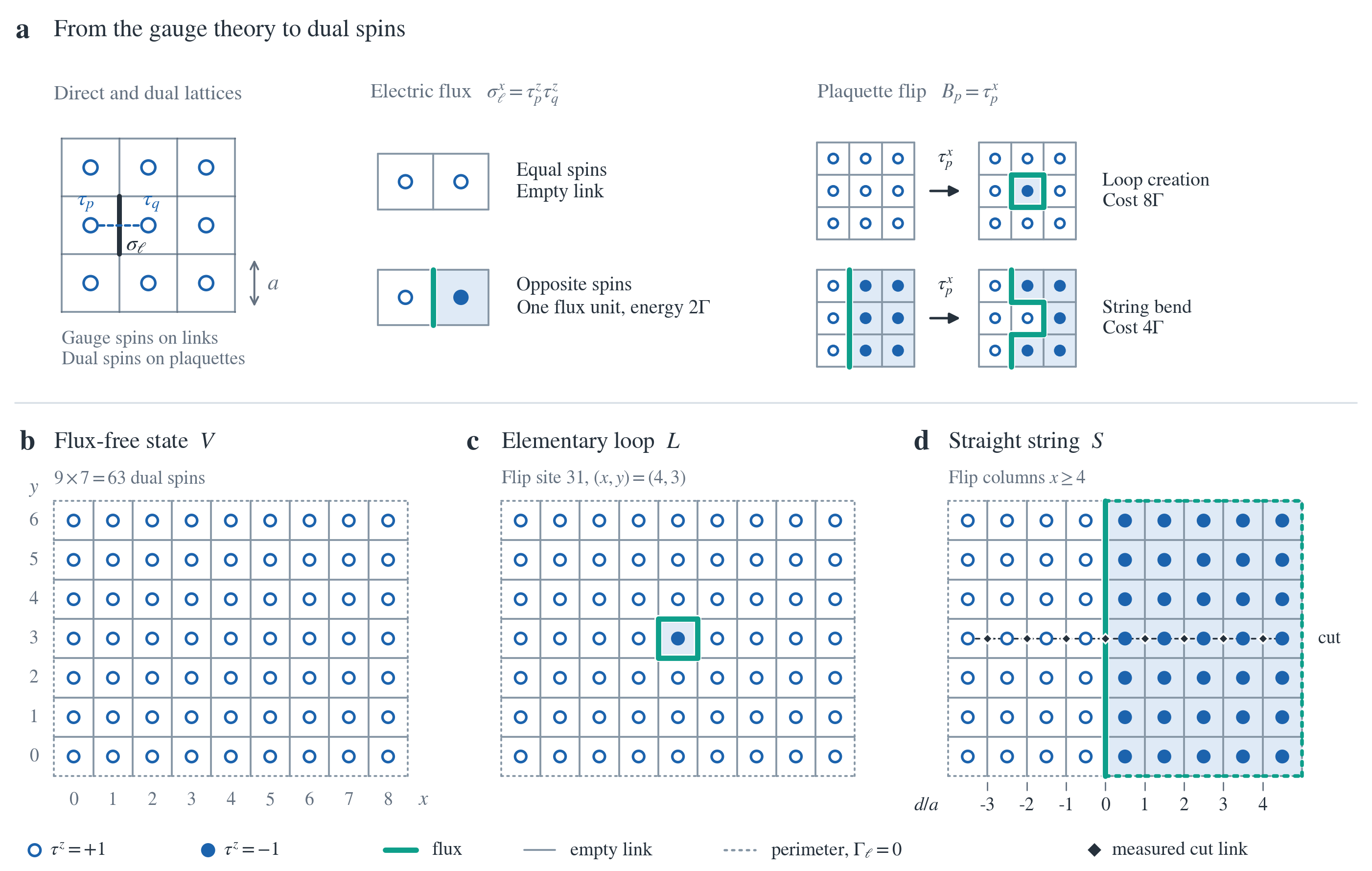}{115mm}{Direct-lattice flux and its dual-spin representation. (a) Gauge spins $\sigma_\ell$ occupy links, while dual spins $\tau_p$ lie at plaquette centres. The lattice spacing is $a$, and the neutral highlighted link identifies $\sigma_\ell$. Equal adjacent dual spins give an empty internal link, whereas opposite spins give one unit of flux with energy $2\Gamma$. The plaquette operator $B_p=\tau_p^x$ flips one dual spin. The local cartoons illustrate creation of a four-link loop at cost $8\Gamma$ and a string bend at cost $4\Gamma$. (b)-(d) The flux-free state $V$, elementary-loop state $L$ and straight-string state $S$ on the $9\times7$ dual patch have 0, 4 and 7 occupied internal links. Open and filled blue circles denote $\tau^z=+1$ and $-1$, and the tinted plaquettes contain flipped spins. Teal segments carry flux. The 32 perimeter links are dotted and have $\Gamma_\ell=0$. The exterior dual spin is fixed to $+1$, giving $q_v=+1$ at every vertex. In $S$, 17 occupied perimeter links close the path formed by the seven occupied internal links. Measured flux sums include the 110 internal links. The dashed line follows dual row $y=3$, with diamonds marking the eight measured cut links at distances $d/a=-3,\ldots,4$ from the initial string.}

\subsection{Initial states and local measurements}\label{sec:preparations}
We label dual sites by $x=0,\ldots,8$ and $y=0,\ldots,6$, with site number $p=x+9y$. Taking $\ket{0}$ to be the $\tau^z=+1$ state, the three preparations illustrated in Fig.~\ref{fig01_lattices} can be written as
\begin{equation}
\begin{aligned}
 \ket{V}&=\ket{0\cdots0},&\ket{L}&=\tau_{31}^x\ket{V},\\
 \ket{S}&=\prod_{x\ge4,\,y}\tau_{x,y}^x\ket{V}.
\end{aligned}
 \label{eq:initial}
\end{equation}
The state $V$ has zero electric flux, whereas $L$ contains an elementary four-link loop created by flipping the central spin. In $S$, the flipped half of the dual lattice produces a straight string of seven internal links joining the lower and upper boundaries. On the full direct lattice, 17 occupied perimeter links close this flux path at zero electric cost. All three preparations are eigenstates of the electric energy at $K=0$. We refer to the evolving state prepared from $V$ as the vacuum background.

For an internal link between dual sites $p$ and $q$, the occupation operator that distinguishes the two flux states is
\begin{equation}
 n_\ell=\frac{1-\sigma_\ell^x}{2}=\frac{1-\tau_p^z\tau_q^z}{2}.
 \label{eq:fluxop}
\end{equation}
The expectation value of $n_\ell$ is the probability of finding flux on that link. For an initial state $s\in\{V,L,S\}$, we write $\avg{O}_{s,t}=\bra{s}U^\dagger(t)OU(t)\ket{s}$, where $U(t)$ is the evolution operator. We then define the link flux and the total internal flux as
\begin{equation}
\begin{aligned}
 e_\ell^{(s)}(t)&=\avg{n_\ell}_{s,t}=\frac{1-\avg{\tau_p^z\tau_q^z}_{s,t}}{2},\\
 F_s(t)&=\sum_{\ell=1}^{110}e_\ell^{(s)}(t).
\end{aligned}
 \label{eq:flux}
\end{equation}
To examine transverse motion, we use the eight internal links crossed by the dashed line in Fig.~\ref{fig01_lattices}(d), along dual row $y=3$. Their signed distances from the initial string are $d=a(x-3)$ for $x=0,\ldots,7$, and we write $e_d^{(s)}$ for the corresponding flux. The initially occupied string link lies at $d=0$.

\section{Quantum circuits, observables and error mitigation}\label{sec:essentials}
\subsection{Digital circuits and evolution protocols}
We implement the time evolution as a sequence of discrete steps of length $\Delta t$. Let $K_j$ be the magnetic coupling during step $j$. The circuit first applies the magnetic rotations and then the electric pair rotations, giving
\begin{equation}
\begin{aligned}
 U_j&=\left[\prod_{\langle pq\rangle}e^{i\Gamma\Delta t\tau_p^z\tau_q^z}\right]
 \left[\prod_pe^{iK_j\Delta t\tau_p^x}\right],\\
 U^{(n)}&=U_nU_{n-1}\cdots U_1.
\end{aligned}
 \label{eq:trotter}
\end{equation}
The rightmost operator acts first, and the time associated with step $n$ is $t_n=n\Delta t$. These are the gates used in both the quantum hardware experiment and the classical circuit calculations. For the product-state preparations and diagonal observables considered here, the expectation values also coincide with those of a symmetric second-order splitting of the two Hamiltonian terms~\cite{Suzuki1990}. The regrouping and the ramp convention are given in Appendix~\ref{sec:circuits}.

To implement a step, define a rotation generated by a Pauli operator $P$ as $R_P(\theta)=\exp(-i\theta P/2)$. The magnetic part consists of $R_x(-2K_j\Delta t)$ on each of the 63 qubits. For the electric part, $R_{zz}(-2\Gamma\Delta t)$ acts on each of the 110 neighbouring pairs. We organize these pair rotations into four layers, with 28, 28, 27 and 27 gates. Within a layer, each qubit belongs to at most one pair. Figure~\ref{fig01b_circuits}(a) summarizes the gate sequence. The QPU patch places dual site $(x,y)$ on physical qubit $10(3+x)+3+y$, so all pairs are directly coupled. Each pair rotation compiles to two controlled-$Z$ gates. A circuit of $n$ steps therefore contains $220n$ two-qubit gates arranged in $8n$ layers. The maximum two-qubit gate count is reached by the 20-step loop-quench circuit, which uses 4,400 controlled-$Z$ gates. Its two-qubit gate depth is 160, the number of sequential layers of two-qubit gates. Further details of the hardware and acquisition are in Appendix~\ref{sec:quantum}.

For the loop quench we set $K/\Gamma=3$, while the string quench scans nine couplings between $0.1$ and $10$. Both use $\Gamma\Delta t=0.05$. We also increase the magnetic coupling gradually according to $K_j=K_fj/15$, with $\Gamma\Delta t=0.1$ and a final time $\Gamma T=1.5$. Seven final couplings cover $K_f/\Gamma=0.5$ to 2. Evolving the vacuum and string preparations through the same ramp lets us separate the response of the initial string from the flux produced in the background. Table~\ref{tab:protocols} collects the parameters of each calculation.

\subsection{From flux amount to flux arrangement}
At the end of a circuit, every dual spin is measured in the $\tau^z$ basis, producing a bitstring of 63 outcomes. Two different bits on neighbouring sites identify an occupied internal link. By multiplying the corresponding spin signs within each shot, we can also construct higher-point correlators from the same bitstrings.

The total flux counts occupied links, while the loop projector reveals how they are arranged. To identify a fully occupied elementary perimeter, let $\mathcal N(p)$ be the four neighbours of an interior dual site $p$, and let $\mathcal I$ contain the 35 interior sites. We define the local projector $\Pi_p$ and its summed expectation as
\begin{equation}
 \Pi_p=\prod_{q\in\mathcal N(p)}\frac{1-\tau_p^z\tau_q^z}{2},
 \qquad N_{\rm elem}=\sum_{p\in\mathcal I}\avg{\Pi_p}.
 \label{eq:projector}
\end{equation}
The projector $\Pi_p$ equals one when the central spin is opposite to all four of its neighbours. Consequently, $N_{\rm elem}$ counts occupied elementary perimeters, including those embedded in larger flux configurations. Its expansion contains ten two-spin and five four-spin correlators per site. Comparing it with $F_s$ gives access to the local rearrangement of flux as the total grows.

\subsection{Symmetry-pooled mitigation and classical comparison}
The correlators entering the flux and loop observables require a correction for signal loss in the QPU measurements. We use symmetry-pooled operator decoherence renormalization (ODR) for this purpose~\cite{Farrell,FarrellDynamics2024,Cai2023}. Alongside each physics circuit, we run reference circuits with known ideal outcomes and the same number of gate blocks. At even depth, a reference evolves forward and then applies the inverse circuit, returning the ideal state to its preparation. The string-quench and ramp references at odd depth leave one known step of evolution. For the loop quench, odd-depth gains are obtained from the even-depth references. The ramp references account for the changing rotation angles by pairing the couplings, as described in Appendix~\ref{sec:quantum}.

The correction, illustrated in Fig.~\ref{fig01b_circuits}(b) and (c), uses symmetries of the Hamiltonian and the chosen preparation. Spatial reflections provide equivalent copies of a local correlator. For the string quench and ramp, we also use the preparation obtained by flipping every dual spin, since even-spin correlators have the same ideal value in the two evolutions. In the loop quench, spatial copies are pooled within each of $V$ and $L$ separately, while the complementary-state echo serves as a separate comparison.

For a set $A$ of sites, let $Z_A=\prod_{p\in A}\tau_p^z$ be the two-spin or four-spin operator of interest. Suppose its symmetry-related copies are indexed by $i=1,\ldots,M$. We write $m_i^{\rm phys}$ and $m_i^{\rm ref}$ for the measured correlators from the physics and reference circuits, and $r_i$ for the known ideal value of the reference. With equal shot numbers, our pooled estimate is
\begin{equation}
 \widehat\mu_A=
 \frac{M^{-1}\sum_i m_i^{\rm phys}}
      {M^{-1}\sum_i m_i^{\rm ref}/r_i}.
 \label{eq:main_odr}
\end{equation}
The denominator is the average attenuation of the equivalent copies, with the sign and ideal value of each reference accounted for before averaging. If the reference and physics circuits have the same attenuation for each copy, their ratio recovers the common ideal correlator even when the attenuation differs among copies. We apply this construction separately to the correlators entering each observable and retain the covariance of quantities extracted from the same shots. Appendix~\ref{sec:quantum} gives the reference circuits, the treatment of unresolved gains and the uncertainty prescriptions. For the vacuum quench, this correction reduces the root-mean-square difference in total flux from $6.5$ to $0.8$ over steps 1 to 8. Across the 504 string-profile values at steps 2 to 8, the corrected flux differs from PP by $0.024$ in root mean square. Further comparisons and the remaining residuals are given in Appendix~\ref{sec:clock}.

\fig{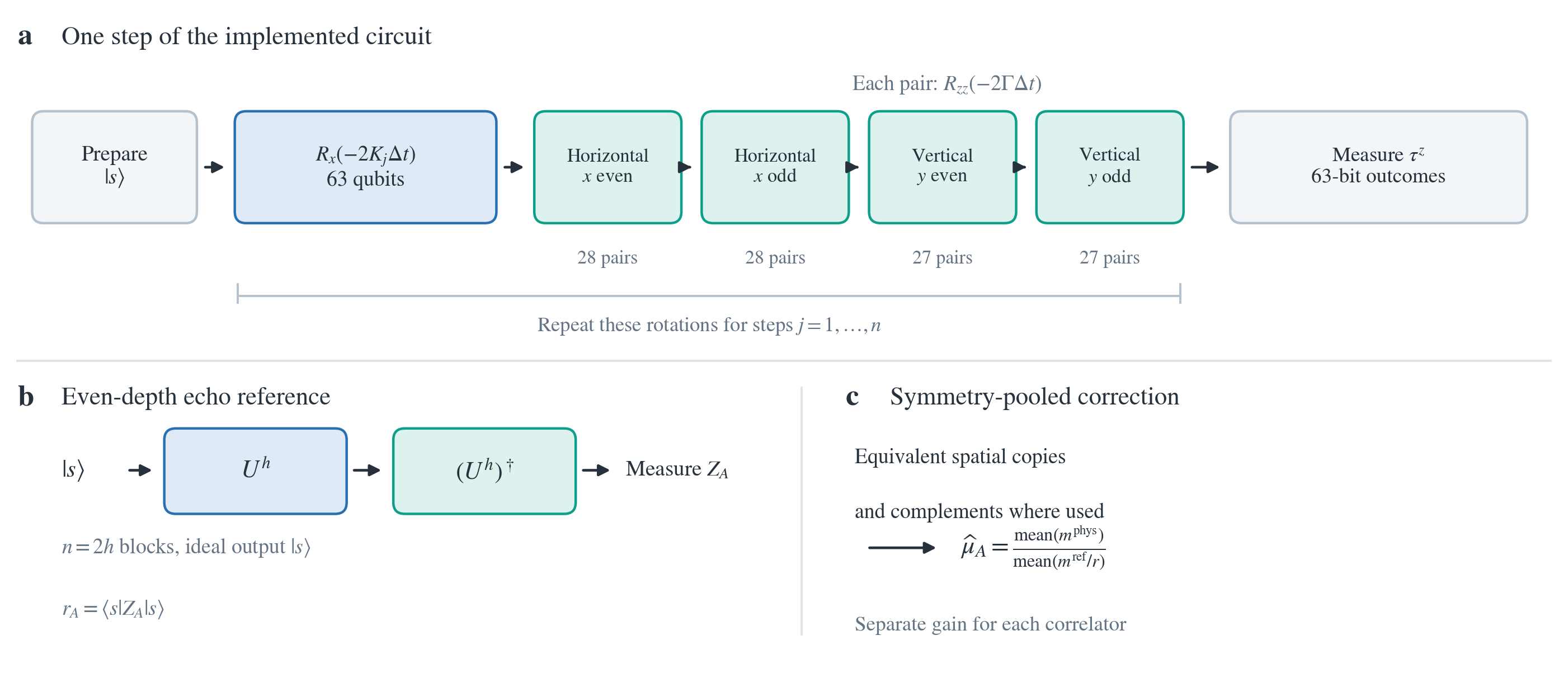}{80mm}{Circuit and symmetry-pooled reconstruction. (a) A schematic of the implemented gate blocks. Each step applies single-qubit $R_x$ rotations to all 63 qubits, followed by four layers of pair rotations $R_{zz}$. The layer labels refer to the parity of the starting coordinate of each dual pair. The blocks are repeated for $n$ steps before measurement. (b) For a constant coupling and even depth $n=2h$, the reference applies $h$ forward steps followed by their inverse. The ideal output is the prepared state $\ket{s}$, and $r_A$ is the ideal reference value of $Z_A$. Odd-depth and ramp references are described in Appendix~\ref{sec:quantum}. (c) Physics and normalized reference measurements are pooled over the symmetry-related copies used in each data set. Complementary preparations are included for the string quench and ramp. The ratio of the pooled physics and normalized reference values gives the corrected estimate of each correlator.}

For the classical benchmark, we use Pauli propagation (PP) that evolves each observable backwards through the same circuit~\cite{Rudolph,Begusic2024}. Projected entangled pair states (PEPS), evaluated with belief propagation (BP), provide additional total-flux curves~\cite{Verstraete2008,Tindall}. We also calculate the total flux with Tensor Torch (\texttt{TeTo}), our library for evolving a finite PEPS. Here a boundary matrix product state (MPS) accounts for the surrounding lattice when we update a pair of tensors~\cite{lubasch2014algorithms}. This gives us an independent flux estimate for the vacuum and seeded loop at $K/\Gamma=3$ and for the straight string at six couplings. For the ramps we use an MPS to represent the evolving state itself~\cite{Schollwock2011,Vidal2004}. The bond dimensions, truncation cutoffs and available convergence checks are described in Appendix~\ref{sec:classical} and identified in the figures.

\section{Electric loops and string dynamics}\label{sec:results}\label{sec:loops}
\subsection{Loop creation and flux redistribution}\label{sec:vacuum}\label{sec:injected}
Starting from the flux-free state, the magnetic quench first creates elementary loops. Further plaquette flips can rearrange their shared boundaries, so the elementary-perimeter occupation and the total flux can reach their maxima at different times. This separation is visible in Fig.~\ref{fig02_loop_populations_flux}. The elementary-perimeter occupation first peaks at step 3, while the total flux continues to increase until step 5. Our measurements resolve this ordering and the subsequent decrease of the perimeter occupation, showing that the growth of electric energy is accompanied by a change in the local arrangement of flux.

\fig{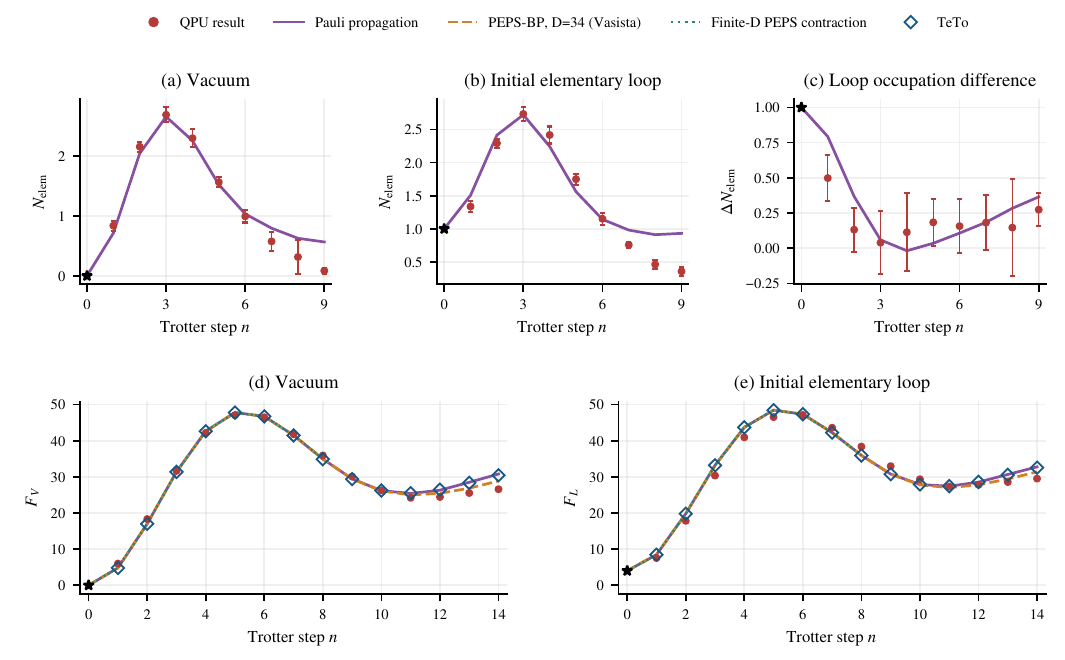}{120mm}{Production and redistribution of electric flux following a quench to $K/\Gamma=3$, with step length $\Gamma\Delta t=0.05$. Panels (a) and (b) show the elementary-perimeter occupation $N_{\rm elem}$ for the vacuum $V$ and the initial loop $L$. Panel (c) gives the difference in these occupations, $N_{\rm elem}^{(L)}-N_{\rm elem}^{(V)}$. Panels (d) and (e) show the total internal fluxes $F_V$ and $F_L$ through step 14. Stars mark the initial values. Purple curves give Pauli propagation (PP). In the flux panels the dashed orange curves give PEPS-BP at $D=34$, the band spans $D=8$ to 34, and the dotted green curves give direct PEPS contractions through step 8. In (d) and (e), the open blue diamonds give the total flux we obtained with TeTo using a full-update PEPS, with bond dimensions \(D=10\) for the state and \(\chi=80\) for the boundary MPS. The PP loop counts are converged through step 8. QPU loop-count bars include all three uncertainty contributions through step 8 for $V$ and step 6 for $L$. In (c) we add the two bars linearly. Flux bars include shot noise and variation between rounds as described in Appendix~\ref{sec:quantum}.}

The motion of independent dual spins provides a reference for understanding this behaviour. For an initially empty internal link, their flux is $[1-\cos^2(2Kt)]/2$. It first rises and then returns to its initial value as the spins undergo complete revivals. With the electric interaction present, the plaquette motions become coupled, their relative phases change, and a broader flux background develops with reduced revivals. The independent-spin limit and the leading interaction correction are derived in Appendix~\ref{sec:regimes}.

From the QPU measurements we extract the early loop occupation in the vacuum with a root-mean-square difference of $0.08$ from PP over steps 1 to 6. The two-spin correlations entering the total flux can be followed for longer. We compare $F_V$ and $F_L$ through step 14, the last step at which the reference circuits resolve all the link correlations for both preparations. Through step 12 the root-mean-square difference between the measured vacuum flux and PP is about one flux unit. At steps 13 and 14 the measured rise is weaker than in PP.

Preparing $L$ places four units of flux around a single plaquette. To follow this disturbance as flux develops elsewhere, we compare the two preparations on links at the same distance from the seed. On the four seeded links the early excess agrees with PP. When summed over the lattice, small offsets on the surrounding links can outweigh this local signal. We therefore use the shell profiles to identify the early response to the seed and the classical calculation to follow its subsequent spread. Figure~\ref{fig03_loop_spreading} of Appendix~\ref{sec:additional} gives the profiles and their spatial moments.

\subsection{A crossover in string persistence}\label{sec:stringquench}\label{sec:strings}
A straight string is an extended flux configuration within this fluctuating field, and the energy required to change its path determines its initial response. Creating an elementary loop in the bulk costs $8\Gamma$. A plaquette flip beside the string replaces one occupied link by three and costs $4\Gamma$. The lower cost allows the string to deform on a different local energy scale from that of bulk loop production, as made explicit by the weak-field calculation in Appendix~\ref{sec:regimes}.

In Fig.~\ref{fig06_string_profiles} we follow the transverse profile across nine couplings. At weak magnetic coupling, most of the flux remains on the central link and the string retains a sharp profile. Neighbouring links acquire visible weight near $K/\Gamma=1$, and at stronger coupling the central contrast falls as a broad background develops. The two snapshots, chosen at common times for every coupling, display how the shape changes across the scan.

\fig{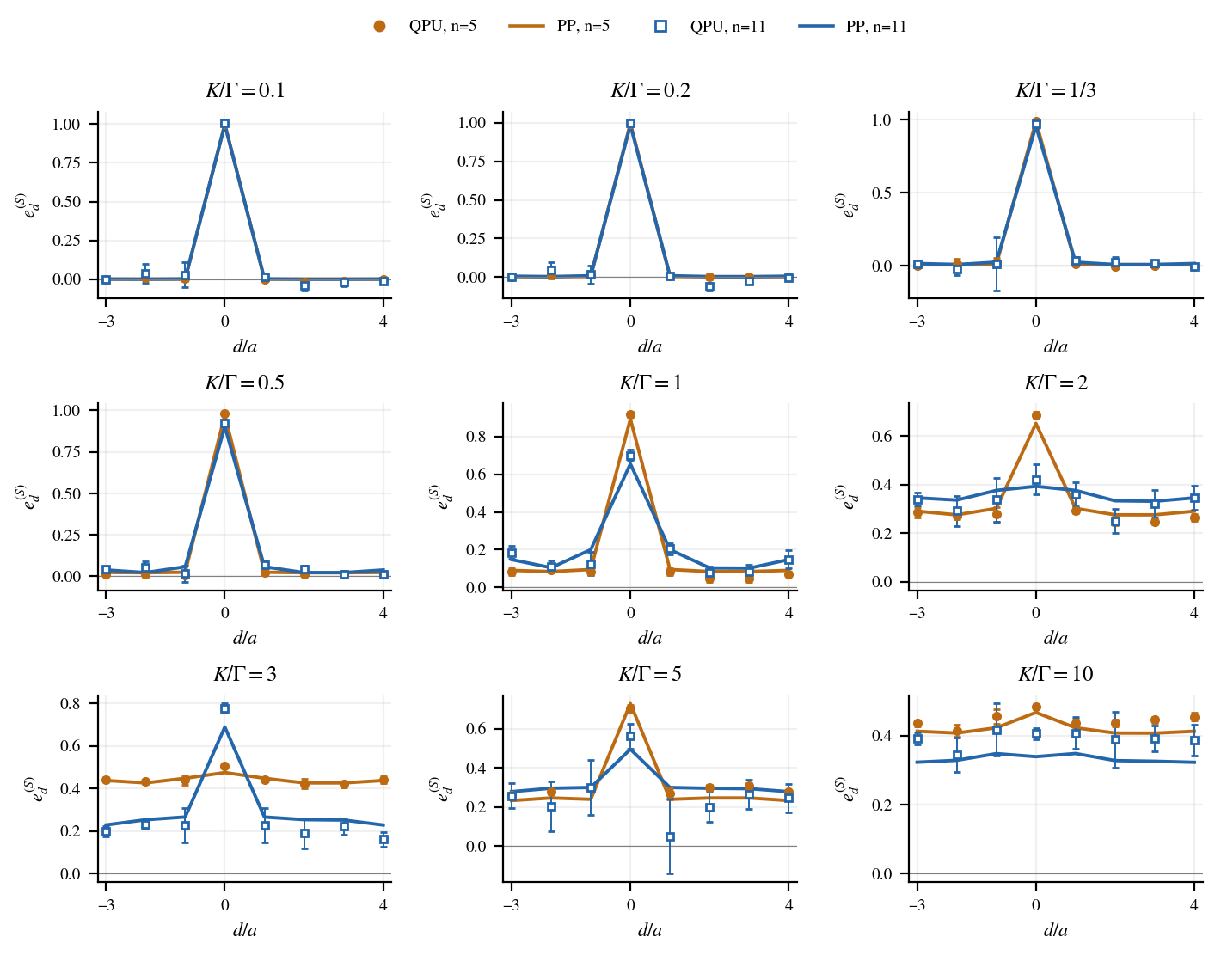}{150mm}{Transverse flux profiles after the string quench, with one coupling and all eight cut links in each panel. Orange circles and blue open squares are corrected QPU measurements at steps 5 and 11, corresponding to $\Gamma t=0.25$ and $0.55$. The curves are PP for the same circuits. As the magnetic coupling increases, the sharp central string gives way to a broader fluctuating background. Appendix~\ref{sec:additional} describes the snapshot selection and retains the subsequent profiles through step 15.}

The time traces of the central link in Fig.~\ref{fig05_string_memory_width} connect these snapshots to the evolution. At weak field the response is small, consistent with the electric cost of deformation. Larger fields produce oscillations whose revivals become progressively less pronounced. To understand the role of the electric interaction, we compare this motion with a reference in which the dual spins evolve independently. This reference starts from the same string state $S$ and retains the magnetic coupling $K$, with the electric pair rotations removed. For the initially occupied central link and the seven initially empty links on the cut, the reference fluxes are
\begin{equation}
\begin{aligned}
 e_0^{\rm free}(t)&=\frac{1+\cos^2(2Kt)}{2},\\
 e_d^{\rm free}(t)&=\frac{1-\cos^2(2Kt)}{2},\qquad d\ne0.
\end{aligned}
 \label{eq:stringfreereference}
\end{equation}
The same magnetic precession can therefore reduce the central occupation and create flux on neighbouring links even when the spins evolve independently. Its periodic revivals give us a reference against which to measure the persistence of the interacting string. Appendix~\ref{sec:regimes} derives these expressions.

\fig{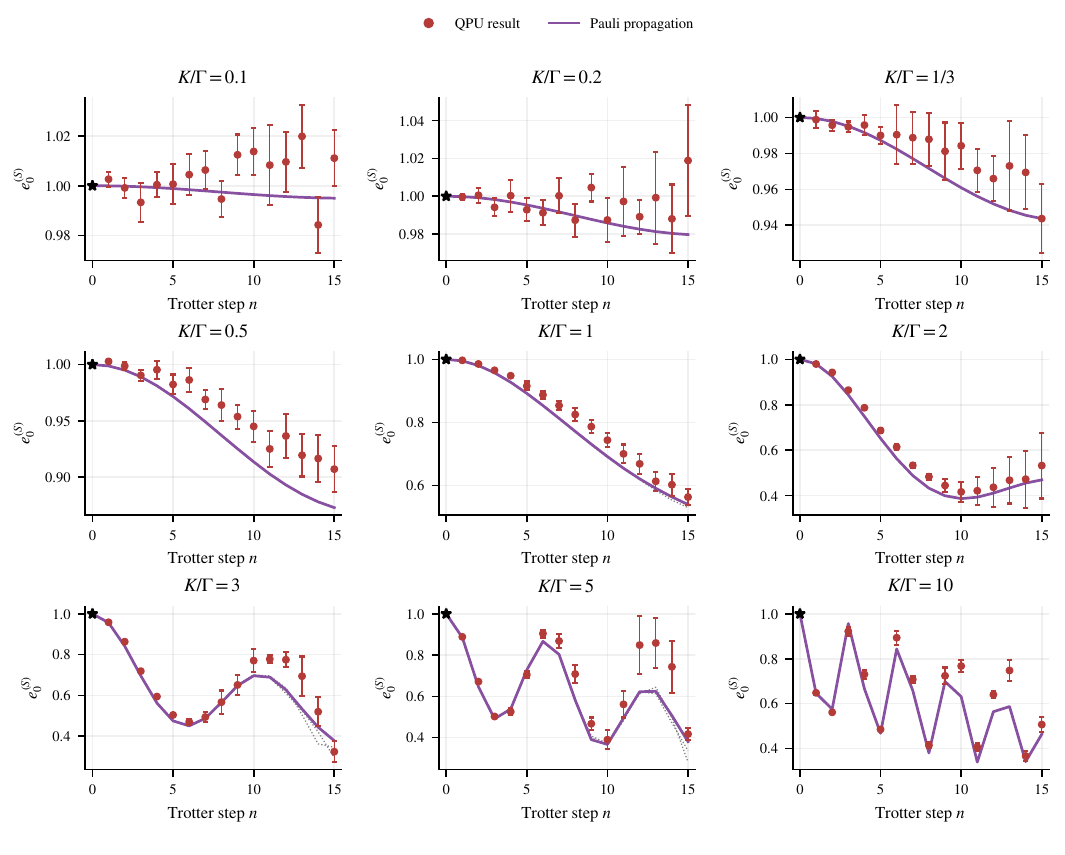}{150mm}{Time evolution of the central-link flux $e_0^{(S)}$ in the string quench at all nine couplings. Points show every available matched QPU step, while the lines are PP and the grey dotted curves give the available truncation-threshold checks. Stars mark the exact initial value. Step 1 provides a reconstruction check based on an exact reference. The early localized response develops into oscillatory relaxation as the coupling increases.}

From the measured link occupations $e_d^{(S)}(t)$ in Eq.~\eqref{eq:flux}, we can ask how much flux leaves the initially occupied link and how clearly the string can still be distinguished from its surroundings. Since flux can return to the central link as the spins precess, a comparison across couplings requires us to follow each quench for the same length of time. We use the known flux after one step to check the reconstruction and begin the average with the next measurement.

For the six couplings with QPU points in Fig.~\ref{fig05b_string_crossover}, we can follow all eight links through step 12 with an estimate of each contribution to their uncertainty. These come from measurement statistics, the spread among reflected links and the comparison of the two complementary string preparations. With one further step at $K/\Gamma=5$, we still recover the pooled flux on the link at $d/a=1$, but the flux from the complementary preparation alone is unresolved there. This is the first link for which the comparison of preparations is incomplete. We therefore take $n_{\rm max}=12$ as the final step for every coupling. For a quantity $f(t)$ the average over the eleven measurement times from $\Gamma t=0.10$ to $0.60$ is
\begin{equation}
 \avg{f}_n=\frac{1}{n_{\rm max}-1}\sum_{n=2}^{n_{\rm max}}f(t_n),
 \qquad t_n=n\Delta t.
 \label{eq:persistenceaverage}
\end{equation}
In the PP calculation and the independent-spin reference we use the same times as in the QPU experiment.

The central link begins with one unit of flux, so its loss at time $t$ is $1-e_0^{(S)}(t)$. We call the ratio of its mean loss to the independent-spin mean loss $\rho$. To retain information about the spatial profile, we also define the contrast $\kappa$ as the average difference between the central occupation and the mean occupation of the other seven cut links. These two quantities are
\begin{equation}
\begin{aligned}
 \rho&=\frac{\avg{1-e_0^{(S)}}_n}{\avg{1-e_0^{\rm free}}_n},\\
 \kappa&=\avg{e_0^{(S)}-\frac17\sum_{d\ne0}e_d^{(S)}}_n.
\end{aligned}
 \label{eq:persistence}
\end{equation}
A value $\rho<1$ means that the electric interaction helps retain flux on the initial string link over the chosen window. When $\rho>1$, the interacting evolution produces greater mean loss than independent precession. In the contrast, the sum runs over $d/a=-3,-2,-1,1,2,3,4$. These links belong to the same evolving string preparation, so $\kappa$ describes the spatial contrast against its surrounding flux. The initial string has contrast one, while a flat profile has contrast zero. Equation~\eqref{eq:stringfreereference} gives the reference values $\rho_{\rm free}=1$ and $\kappa_{\rm free}=\avg{\cos^2(2Kt)}_n$. Both $\rho$ and $\kappa$ are dimensionless.

For a quench to $K/\Gamma=1$, we find from Fig.~\ref{fig05b_string_crossover} that the central link loses only $0.73\pm0.08$ times as much flux on average as it would under independent precession. At $K/\Gamma=2$ the interacting string has the greater loss, with $\rho=1.18\pm0.08$. Here the revivals of the central flux are weaker, and the smaller value of $\kappa$ tells us that the string also stands out less clearly against the flux on neighbouring links. We thus observe a finite-time crossover in string persistence on the QPU between these two couplings, in agreement with PP. As a check on its location, we repeated the comparison at these couplings using step 11 or step 13 as the last measurement. In both cases the two loss ratios fall on opposite sides of one.

\fig{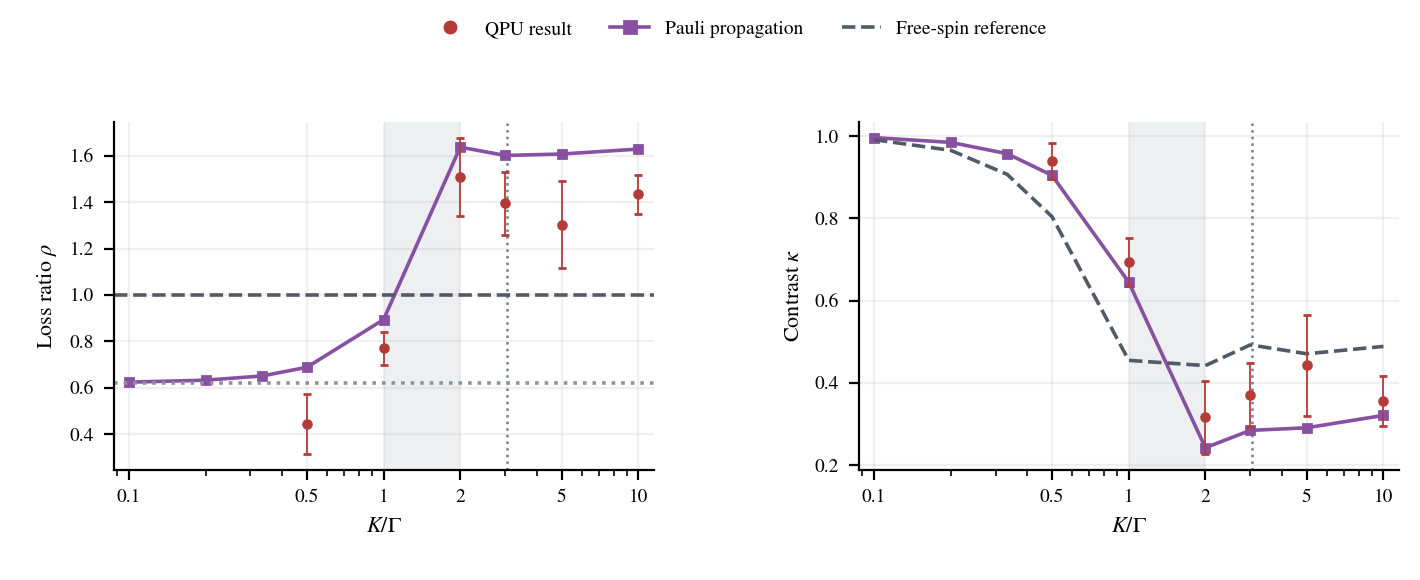}{72mm}{Finite-time crossover in string persistence following a quench to each fixed coupling. From the fluxes of Eq.~\eqref{eq:flux} we obtain the loss ratio $\rho$ and the contrast $\kappa$ defined in Eq.~\eqref{eq:persistence}, using the eleven measurement times from step 2 through step 12 in Eq.~\eqref{eq:persistenceaverage}. On the left, the central-link loss is given in units of its independent-spin value. The dashed line marks $\rho_{\rm free}=1$ and the horizontal dotted line gives the weak-field estimate of Eq.~\eqref{eq:weaklossratio}. For the contrast on the right we subtract the mean flux on the other seven cut links from the central-link flux. The dashed curve gives the independent-spin contrast $\kappa_{\rm free}=\avg{\cos^2(2Kt)}_n$ over the same times. Circles denote the QPU measurements at the six couplings with a resolved loss ratio and squares give PP. The grey band spans the two couplings on either side of the crossover. The vertical dotted line marks the equilibrium critical coupling $K/\Gamma\simeq3.04$. Table~\ref{tab:persistence} gives the numerical values and the uncertainty prescription.}

The equilibrium confinement transition of the same model occurs at $K/\Gamma\simeq3.04$~\cite{Blote}, above the interval in which we observe the crossover after the quench. The lower deformation cost and the energy introduced by the quench help explain why relaxation of the string can occur below that coupling. This interpretation connects our measurements with studies of constrained interface motion and melting in the dual magnet~\cite{Balducci2022,Pavesic2025}, and with the distinct ordering behaviour found after quenches~\cite{Hashizume2022}. The link profiles place these questions in the setting of a fluctuating gauge field. Appendix~\ref{sec:additional} contains the complete totals, later profiles, averaging-window checks and quantitative residuals.

\subsection{String response to a coupling ramp}\label{sec:ramp}
We next increase the magnetic coupling gradually to study a different route to string deformation. Because the vacuum also develops flux during the ramp, we subtract its profile from that of the string preparation. Let $N_S$ and $N_V$ be the flux sums over the eight-link cut. The excess profile $\delta e_d$, its total $N_{\rm str}$ and its squared width $w_{\rm excess}^2$ are
\begin{equation}
\begin{aligned}
 \delta e_d&=e_d^{(S)}-e_d^{(V)},\\
 N_{\rm str}&=N_S-N_V=\sum_d\delta e_d,\\
 w_{\rm excess}^2&=\frac{\sum_dd^2\delta e_d}{N_{\rm str}}.
\end{aligned}
 \label{eq:excess}
\end{equation}
The width measures the spread of the excess around the initial string position. It is related to the flux-profile observables used in studies of string roughening~\cite{DiMarcantonio}. In the present calculation it characterizes the state reached after the specified ramp of duration $\Gamma T=1.5$.

In the MPS calculation, excess flux moves smoothly from the central link to its neighbours as the final coupling increases. Across the seven ramps, the final excess width grows from $0.18a$ to $1.16a$. At weak coupling, the amplitude of a local deformation is $K_f/(4\Gamma)$, giving the estimate $w_{\rm excess}\simeq\sqrt{2}\,aK_f/(4\Gamma)$. The first ramp endpoint lies close to this estimate, while larger couplings produce a wider profile. Appendix~\ref{sec:additional} contains the full endpoints, bond-dimension comparisons and the discretisation check.

The integrated excess decreases as the vacuum background grows. This behaviour has a simple interpretation in a $\Ztwo$ gauge theory, where electric flux adds modulo two. If a background loop and the string occupy the same link, their contributions cancel on that link. The excess profile therefore depends on their combined occupation statistics. A factorized estimate of this effect is developed in Appendix~\ref{sec:regimes}.

The central-link measurements for all seven ramps are shown in Fig.~\ref{fig07_ramp_central}. The QPU measurements follow the initial deformation through approximately the first ten steps, after which the measured central flux decreases more rapidly than the MPS result. Since the transverse second moment assigns larger weights to distant links, it is more sensitive to their errors. The present QPU measurements therefore resolve the central-link response more accurately than the excess width. The full profiles and uncertainty analysis are given in Appendix~\ref{sec:additional}.

\fig{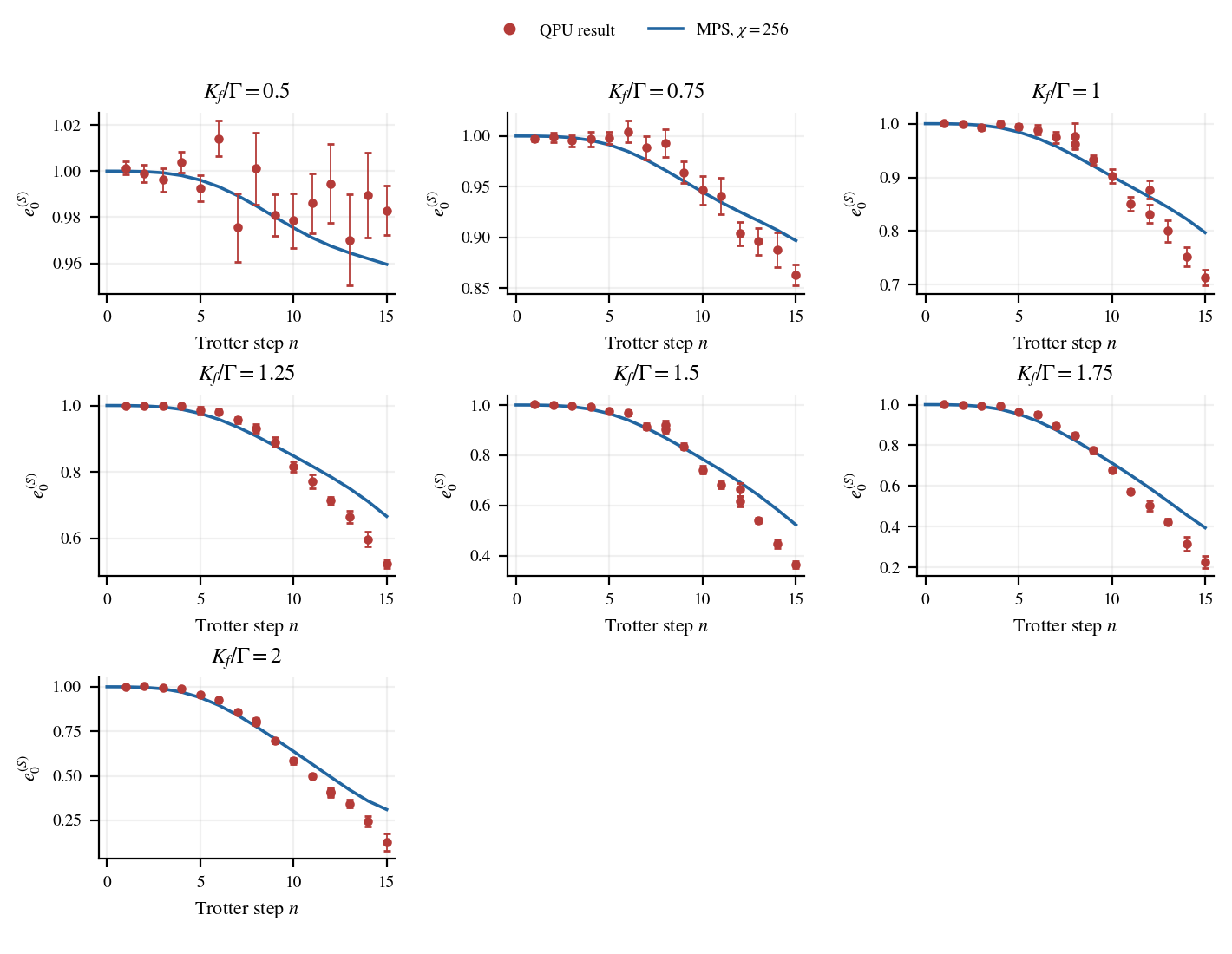}{147mm}{Central string-link dynamics during the seven coupling ramps. The coupling increases as $K_j=K_fj/15$ and reaches the stated $K_f$ at step 15. Lines give MPS results at bond dimension $\chi=256$ for the executed gates, and points show the corrected QPU measurements. The bars combine shot statistics, scatter between rounds and the reference diagnostics described in Appendix~\ref{sec:quantum}. The complete time traces show the early response and its later departure from the classical curves.}

\section{Discussion}\label{sec:discussion}
By solving the constraints before the simulation, we have followed the dynamics of a two-dimensional gauge field on an 80-site lattice using 63 qubits on the QPU. The same encoding lets us examine local loop creation and an extended string within one experiment. Plaquette flips generate closed flux, the overlap of loops changes the occupation of elementary perimeters, and the magnetic interaction also deforms the string. Measurements of these quantities together connect the growth of electric energy with the evolution of its spatial structure.

The change in string persistence across the coupling scan is a central result of our study. At weak magnetic coupling, the electric cost of deformation restricts the response. As the coupling becomes stronger, revivals are reduced and the string becomes part of a broader flux background. A related form of persistence appears in the work of Bacciconi \emph{et al.}, who used Clifford-augmented matrix product states to follow a flux tube after a local transverse displacement~\cite{BacciconiFluxTubes2026}. Under strong confinement they found that the disturbance stayed near its initial position for long times. In our experiment the coupling changes throughout the lattice, and the central-link loss and contrast measure how much of the original string survives in the flux produced around it. The comparison with independent spins also connects these measurements with studies of interacting domain walls~\cite{Balducci2022,Pavesic2025}.

The coupling ramps extend this picture to a more gradual evolution. Classical profiles distinguish the excess string flux from background production, while our measurements on quantum hardware follow the early local response. Longer ramps and several string lengths could connect these dynamics with equilibrium roughening~\cite{DiMarcantonio}. A measurement of the magnetic plaquette term would probe energy exchange directly.

With dynamical matter we could also measure the charges produced as a string breaks and follow their motion together with the flux~\cite{Cochran2025,GonzalezCuadra2025,Cobos2025,Stelea2026,XuTrappedIon2026,JoshiTrappedIon2026}. Tensor-network calculations illustrate how the breaking mechanism depends on the gauge theory. In spin-one quantum link electrodynamics the ground-state string can break in two stages~\cite{CaoQuantumLink2026}, while in an $\mathrm{SU}(2)$ theory a string can decay into mesons and baryon-antibaryon pairs~\cite{CataldiNonAbelian2026}. The exact encoding and reconstruction of local flux patterns provide a starting point for these extensions.

\section{Conclusions}\label{sec:conclusions}
We have studied electric-loop and string dynamics in a pure $\Ztwo$ gauge theory on a square lattice with 80 sites and 142 links, encoded exactly in 63 superconducting qubits. The measurements resolve early loop production and its redistribution. From the string profiles we demonstrate a finite-time crossover in persistence on the QPU, with the change between $K/\Gamma=1$ and 2 established through the central-link loss and spatial contrast. Analytical limits and classical simulations relate this behaviour to the electric cost of deformation and the interaction between plaquette motions. The symmetry-pooled reference circuits make it possible to reconstruct the higher-point correlators while retaining the spatial information in the measured bitstrings. Together, the encoding, measurements and comparisons provide a route to studying the real-time dynamics of extended electric flux in two spatial dimensions.
\begin{acknowledgments}
The work reported here is performed using the IBM Quantum Credits received by IR and, in part, using the access provided by TCS Research to BITS Pilani.  We acknowledge useful discussions during meetings of the QC4HEP working group.
Research of IR is supported by the cross-discipline research fund (C1/23/185) from BITS-Pilani.
RB and GAP thank support from an intramural grant CDRF C2/24/282 from BITS Pilani, and from ANRF India through ANRF/ARG/2025/009241/PS. 
E.R. is supported by the Eric \& Wendy Schmidt Fund for Strategic Innovation (grant agreement SIF-2023-004)
Claude Fable 5.2 was used in streamlining some of the codes.
\end{acknowledgments}

\section*{Data availability}
All the codes and data will be made available upon reasonable request.
\appendix

\section{Methods}\label{sec:methods}
Here we describe the circuits used in the classical calculations and on the QPU, followed by the classical approximations and the quantum error-mitigation procedure. For the latter, we start from individual measurement bitstrings and show how their correlations enter the final observables and uncertainties.

\label{sec:circuits}
\noindent\textit{Common evolution circuits.}
Using the rotation convention $R_P(\theta)=\exp(-i\theta P/2)$, one step of Eq.~\eqref{eq:trotter} applies $R_x(-2K_j\Delta t)$ to each of the 63 spins, followed by $R_{zz}(-2\Gamma\Delta t)$ on the 110 neighbouring pairs. The pair gates are arranged in four layers. Horizontal pairs beginning at even and odd $x$ give 28 gates in each of the first two layers, and vertical pairs beginning at even and odd $y$ give 27 in each of the remaining layers. Each layer acts on disjoint pairs. Barriers preserve this order through compilation.

\begin{table*}[t]\centering\small
\begin{tabular}{p{27mm}p{17mm}p{75mm}p{16mm}p{14mm}}
\toprule
Experiment & States & Couplings & $\Gamma\Delta t$ & Steps\\\midrule
Loop quench & $V,L$ & $K_j/\Gamma=3$ & $0.05$ & 1 to 20\\
String quench & $S$ & $K_j/\Gamma=0.1,0.2,1/3,0.5,1,2,3,5,10$ & $0.05$ & 1 to 20\\
Coupling ramp & $V,S$ & $K_j=K_fj/15$ with $K_f/\Gamma=0.5,0.75,1,1.25,1.5,1.75,2$ & $0.1$ & 0 to 15\\
Ramp check & $V,S$ & $K_j=K_fj/10$ with $K_f/\Gamma=1,1.5$ & $0.15$ & 0 to 10\\\bottomrule
\end{tabular}
\caption{The experiments. In a quench the coupling is constant. In a ramp it grows linearly to $K_f$, and a circuit stopped at step $n<15$ is the unfinished ramp. The link-by-link string-quench figures stop at step 15, where the classical comparison ends. The ten-step ramp check is classical only.}\label{tab:protocols}
\end{table*}

In the fifteen-step ramp we use $K_j=K_fj/15$ at every sampled depth. Stopping the circuit at step $n$ therefore gives the first $n$ steps of the same ramp. For the classical ten-step check we use $K_j=K_fj/10$ and a longer step, keeping the total duration fixed. Table~\ref{tab:protocols} summarizes these prescriptions.

\noindent\textit{Splitting of the electric and magnetic evolution.}
To relate the implemented ordering to a symmetric product formula, write $H_K$ and $H_\Gamma$ for the magnetic and electric terms of Eq.~\eqref{eq:dualH}. At constant coupling, one implemented step is $U=e^{-iH_\Gamma\Delta t}e^{-iH_K\Delta t}$. Let $S$ denote the symmetric step. Regrouping its electric factors gives
\begin{equation}
\begin{aligned}
 S&=e^{-iH_\Gamma\Delta t/2}e^{-iH_K\Delta t}e^{-iH_\Gamma\Delta t/2},\\
 U^{(n)}&=e^{-iH_\Gamma\Delta t/2}S^n e^{+iH_\Gamma\Delta t/2}.
\end{aligned}
 \label{eq:strang}
\end{equation}
Each initial state is an eigenstate of $H_\Gamma$, and each measured operator commutes with it. The outer factors therefore leave these expectation values unchanged, so that they coincide with those of the symmetric formula. Its splitting error per step is of order $\Delta t^3$~\cite{Suzuki1990}. When $K_j$ varies, the same argument replaces $S^n$ by the ordered product of the corresponding symmetric steps. The ramp retains its specified endpoint values $K_j$. In Fig.~\ref{fig10_ramp_controls} we compare two such discretisations at fixed duration.

The first step offers an exact check of the reconstruction. Its final pair rotations commute with the measured operators, leaving the flux equal to that under independent-spin evolution. The total is $55\sin^2(2K_1\Delta t)$ for $V$ and $55-48\cos^2(2K_1\Delta t)$ for $S$. We use step 1 as a reconstruction check in the string-quench comparisons.

\subsection{Classical methods}\label{sec:classical}
\heading{Pauli propagation}
For a measured operator $O$ and an initial product state $\ket{s}$, the desired expectation is $\bra{s}U^{(n)\dagger}OU^{(n)}\ket{s}$. Pauli propagation evaluates it by evolving the operator backwards through the circuit. The evolved operator is expanded in Pauli strings $P_\nu$, each a product of single-site identities and Pauli matrices, with coefficients $c_\nu$,
\begin{equation}
 U^{(n)\dagger}OU^{(n)}=\sum_\nu c_\nu P_\nu.
 \label{eq:pp}
\end{equation}
Each circuit gate is a rotation generated by a Pauli string $P'$. Terms that commute with $P'$ pass through the gate unchanged, whereas an anticommuting term splits into two contributions,
\begin{equation}
\begin{aligned}
 R_{P'}(\theta)^\dagger P_\nu R_{P'}(\theta)
 &=P_\nu\cos\theta+iP'P_\nu\sin\theta,\\
 &\hspace{-30mm}\text{when }P'P_\nu=-P_\nu P'.
\end{aligned}
 \label{eq:ppgate}
\end{equation}
Applying this rule gate by gate builds the expansion in Eq.~\eqref{eq:pp}~\cite{Rudolph}. Similar expansions have reproduced large Ising circuits~\cite{Begusic2024}. Once the operator has been propagated to the initial product state, only strings composed of identities and $\tau^z$ contribute. Their expectations are fixed by the initial spin signs.

We keep the expansion finite by discarding terms with $|c_\nu|$ below a threshold $\epsilon_{\rm PP}$ as they arise. For the loop counts we also discard strings acting on more than $k_{\max}$ sites.

For the link-by-link string-quench curves we use $\epsilon_{\rm PP}=10^{-5}$. We recomputed the string link at $10^{-4}$ and $3\times10^{-5}$ for $K/\Gamma=1,3,5$, and at $10^{-6}$ through step 11 for $K/\Gamma=1$. These comparisons appear as grey curves in Fig.~\ref{fig05_string_memory_width}. The loop counts were calculated at $\epsilon_{\rm PP}=10^{-5}$ and $3\times10^{-6}$ with $k_{\max}=4,6,8,10$. The plotted curves use $3\times10^{-6}$ and the values of $k_{\max}$ listed in Table~\ref{tab:ppweights}.

\begin{table*}[t]\centering\small
\begin{tabular}{c*{9}{c}}
\toprule
Step $n$ &1&2&3&4&5&6&7&8&9\\\midrule
$k_{\max}$ for $V$ &6&8&8&8&8&10&10&10&10\\
$k_{\max}$ for $L$ &6&8&8&8&8&8&10&10&10\\\bottomrule
\end{tabular}
\caption{Largest number of sites on which a retained Pauli string acts, for the loop counts of Fig.~\ref{fig02_loop_populations_flux}.}\label{tab:ppweights}
\end{table*}

We regard a loop count as converged when two conditions are met on changing either the threshold or successive values of $k_{\max}$. The changes of its individual correlators must add up to at most $0.05$ in the loop count, and the largest change of a single correlator must be at most $0.02$. Steps 1 to 8 satisfy these criteria. At step 9 the summed change is $0.087$ for $V$ and $0.062$ for $L$, placing that step outside the converged window identified in the captions.

For the central link, the threshold comparisons agree to $0.003$ through step 12 at $K/\Gamma=1$ and to $0.02$ through step 11 at $K/\Gamma=3$ and 5. At the latter two couplings the differences grow to about $0.1$ at steps 14 and 15. These comparisons indicate the useful window for that observable.

We also tested PP for the ramp at $\epsilon_{\rm PP}=10^{-4}$ and $3\times10^{-5}$ with $k_{\max}=6$ and $8$. At $K_f/\Gamma=1$, the resulting widths range from $0.38a$ to $0.49a$. We therefore use MPS for the ramp reference.

\heading{Projected entangled pair states with belief propagation}
In a PEPS, each dual site carries a tensor with one index for the two spin states and one index of dimension at most $D$ towards each neighbour~\cite{Verstraete2008}. Applying a two-site gate merges the corresponding tensors, which are then separated by a singular-value decomposition retaining at most $D$ components. Both this update and the evaluation of expectation values require information about the rest of the network. Belief propagation supplies an approximate environment by passing a message matrix between neighbouring sites and iterating the messages towards a fixed point~\cite{Tindall}. The construction is exact on a tree and approximate on the square lattice, and has been used for large Ising circuits and spin dynamics~\cite{Tindall2024,Tindall2026}.

The PEPS-BP calculations were performed by A.~Vasista. For the loop quench at $K/\Gamma=3$, the total flux of $V$ and $L$ was calculated at $D=2$ and at even $D$ from 8 to 34. Figure~\ref{fig02_loop_populations_flux} displays the $D=34$ result and the spread from $D=8$ to 34. The stored values at $D=24$ to 34 agree to six decimals. The nine string total-flux curves have one stored bond dimension, $D=34$. As a separate check of the contraction, the finite-$D$ state was also contracted directly through step 8 for $D=8,10,11,12$. For the vacuum flux, PP and PEPS-BP agree to better than $0.1$ through step 10, with their difference reaching $2.7$ beyond step 12. Convergence in $D$ and accuracy of the BP contraction are distinct checks.

\heading{Full-update PEPS with TeTo}\label{sec:teto}
Starting from the chosen spin configuration on the open $9\times7$ dual lattice, \texttt{TeTo} applies the Pauli rotations of Eq.~\eqref{eq:trotter} in circuit order to a finite PEPS~\cite{verstraete2004renormalization}. A gate acting on two neighbouring sites can increase the dimension of the bond between them. In the full update we fit the two tensors to the state just after the gate while retaining a bond of dimension $D$~\cite{jordan2008classical,lubasch2014algorithms}. To include the surrounding lattice in this fit, we contract its bra and ket tensors row by row from opposite edges. After each row we keep a boundary MPS of bond dimension at most $\chi$.

We tested these two approximations by repeating the evolution with larger bond dimensions. For the vacuum and the seeded loop, raising $(D,\chi)$ from $(8,64)$ to $(10,80)$ changed the total flux by less than $1.4\times10^{-3}$ over the 14 steps shown in panels (d) and (e) of Fig.~\ref{fig02_loop_populations_flux}. For the six string quenches marked by diamonds in Fig.~\ref{fig04_string_total}, raising $\chi$ by $50\%$ at fixed $D$ changed the flux by less than $1.7\times10^{-5}$ through step 15.

At large $D$, the tensors formed during a row contraction can fill the memory of a single graphics processing unit (GPU). In its multi-GPU mode, \texttt{TeTo} splits each large tensor along an index that survives as many subsequent contractions as possible~\cite{pan2026parallelizing}. One process manages each GPU, and the processes communicate through the NVIDIA Collective Communications Library (NCCL). When the boundary absorbs a row, the code distributes the new bond across the GPUs. To compress this bond, it can use a tall-skinny QR factorization followed by a singular-value decomposition of the smaller triangular factor~\cite{demmel2012communication}, or a randomized singular-value decomposition~\cite{halko2011finding}.

We implemented \texttt{TeTo} in PyTorch and used double-precision complex arithmetic (\texttt{complex128}) for the flux calculations. The workstation has a 32-core, 64-thread AMD Ryzen Threadripper 9970X, 125~GiB of system memory and two NVIDIA GeForce RTX~5090 GPUs with 32~GB each. The cards communicate over PCIe.

\heading{Matrix product states}
An MPS arranges its tensors along a chain~\cite{Schollwock2011}. We order the dual lattice column by column, using chain index $i=7x+y$. Vertical neighbours are then adjacent along the chain, while horizontal neighbours are seven positions apart. The bond dimension $\chi$ limits the entanglement retained across a chain cut. We apply the circuit gates one at a time, followed by truncated singular-value decompositions~\cite{Vidal2004}.

The MPS calculations use the \texttt{CircuitMPS} class of quimb~\cite{Gray}, a singular-value cutoff of $10^{-12}$, and normalization of each expectation by the state norm. We ran all seven ramps for both initial states at $\chi=128$ and $256$, storing the flux after every step. The figures show $\chi=256$. Across the stored values, the largest change between the two bond dimensions is $7.95\times10^{-4}$, and the excess width changes by at most $2\times10^{-3}a$ at $K_f/\Gamma=2$. The ten-step checks at $K_f/\Gamma=1$ and $1.5$ use the same bond dimensions. Small-lattice state-vector calculations were used to check the gate order, lattice-to-chain mapping and measurement code.

\subsection{Quantum experiments and error mitigation}\label{sec:quantum}
\heading{QPU, shots and randomisation}
The circuits were run on the IBM QPU \texttt{ibm\_phoenix}. We mapped dual site $(x,y)$ to physical qubit $10(3+x)+3+y$, obtaining a square patch with the connectivity required by the circuit. As discussed in the main text, each $R_{zz}$ compiles to two controlled-$Z$ gates, giving $220n$ two-qubit gates in $8n$ layers for $n$ steps. In particular, the fifteen-step ramp uses 120 two-qubit layers. Direct coupling of every pair allows the gates to act in place. The deepest loop-quench circuits have 20 steps and 4,400 controlled-$Z$ gates in 160 layers. Their total depth is 821 including single-qubit gates, or about 900 for the echoes, and each shot takes $29\,\mu$s.

We measured each circuit in five rounds. The loop quench used $20{,}000$ shots per circuit per round, and the string quench used $10{,}000$ for each preparation and reference. For the ramps in Sec.~\ref{sec:ramp}, the corresponding numbers were $2{,}048$ at intermediate steps, $8{,}192$ at step 15 and $1{,}024$ for the measured initial states. We ran the 112 ramp jobs on 13 and 14 November 2026 (UTC) and collected $10{,}833{,}920$ shots.

We used gate and measurement twirling, in which random Pauli operations are accompanied by compensating changes to the gates or to the interpretation of output bits. The resulting circuit variants have the same ideal action and average coherent errors into an incoherent description~\cite{Wallman2016}. The ramp used 32 randomized versions of each circuit, while the quenches used the vendor runtime default. Dynamical decoupling was disabled during idle times. Within each ramp job, vacuum and string circuits were interleaved with their references and complementary preparations. The analysis and its uncertainty rules were fixed before consulting the classical results.

\heading{Correlators and their covariance}
One shot consists of executing a circuit and measuring all qubits. We write the resulting bitstring as $b=(b_0,\ldots,b_{62})$, where bit $b_p$ gives the spin sign $(-1)^{b_p}$. For an ideal circuit starting from $\ket{s}$, the probability of obtaining $b$ is
\begin{equation}
 \mathrm{Pr}_{s,n}(b)=\bigl|\bra{b}U^{(n)}\ket{s}\bigr|^2 .
 \label{eq:born}
\end{equation}
For a link between $p$ and $q$, the two-spin correlator can be reconstructed from $N$ shots as
\begin{equation}
\begin{aligned}
 \avg{\tau_p^z\tau_q^z}_{s,t_n}
 &=\sum_b\mathrm{Pr}_{s,n}(b)(-1)^{b_p+b_q}\\
 &\simeq\frac{1}{N}\sum_{k=1}^N(-1)^{b_p^{(k)}+b_q^{(k)}}.
\end{aligned}
 \label{eq:reconstruct}
\end{equation}
Here $b^{(k)}$ denotes the bitstring of shot $k$. Equal bits contribute $+1$ to the correlator and different bits contribute $-1$, so the link occupation is the fraction of shots with different bits. For example, the three outcomes $(0,0)$, $(0,1)$ and $(0,0)$ give a correlator estimate of $1/3$ and a flux estimate of $1/3$.

The same construction extends to products of more spins. For a set of sites $A$, define $Z_A=\prod_{q\in A}\tau_q^z$. Its value in one shot is the product of the selected spin signs, or $(-1)^{\sum_{q\in A}b_q}$. Site 0 is the rightmost character of a stored bitstring. We select the characters corresponding to $A$, sum their bits and take the parity. Averaging this value over the $N_c$ shots of circuit $c$ gives
\begin{equation}
 m_{c,A}=\frac{1}{N_c}\sum_{\rm shots}(-1)^{\sum_{q\in A}b_q}.
 \label{eq:parity}
\end{equation}
We use $m_{c,A}$ for the measured value of the correlator $Z_A$. The parity sum is accumulated as an integer over all rounds before division, preserving exact cancellations. Let $\mu_A=\avg{Z_A}$ denote the ideal value in the physics circuit and $\widehat\mu_A$ its corrected estimate. For the link between $p$ and $q$, the corrected flux is
\begin{equation}
 \widehat e_{pq}=\frac{1-\widehat\mu_{\{p,q\}}}{2}.
 \label{eq:fluxestimate}
\end{equation}
Correlators extracted from the same shots are statistically correlated. Because $(\tau_q^z)^2=1$, the product of $Z_A$ and $Z_B$ is $Z_{A\triangle B}$, where $A\triangle B$ contains the sites belonging to exactly one of $A$ and $B$. The unbiased estimate of the covariance between the two averages is
\begin{equation}
 C^{(c)}_{AB}=\frac{m_{c,A\triangle B}-m_{c,A}m_{c,B}}{N_c-1}.
 \label{eq:paritycov}
\end{equation}

\heading{The loop projector in terms of correlators}
The loop projector illustrates how the bitstring correlators are combined. Labelling the four neighbours of an interior site $p$ by $q_1,\ldots,q_4$, we expand Eq.~\eqref{eq:projector} as
\begin{equation}
\begin{aligned}
16\Pi_p={}&1-\sum_iZ_{\{p,q_i\}}+\sum_{i<j}Z_{\{q_i,q_j\}}\\
 &-\sum_{i<j<k}Z_{\{p,q_i,q_j,q_k\}}+Z_{\{q_1,q_2,q_3,q_4\}}.
\end{aligned}
 \label{eq:expanded}
\end{equation}
There is one constant, ten two-spin correlators and five four-spin correlators in this expansion. To check it, consider a shot in which the central spin is flipped while its neighbours keep their initial orientation. The four correlators in the first sum are $-1$, the six in the second are $+1$, the four in the third are $-1$ and the last is $+1$. The right-hand side is then $1+4+6+4+1=16$, giving $\Pi_p=1$. We correct each of the fifteen correlators using its own reference and combine the results with the coefficients in Eq.~\eqref{eq:expanded}. Summing over the 35 interior sites gives $\widehat N_{\rm elem}$. Products of two projectors, which measure correlations between loops, are treated in the same way.

\heading{Pooling symmetric copies}
ODR uses a reference with a known ideal expectation to estimate the attenuation of an observable~\cite{Farrell,FarrellDynamics2024}. Echo references accomplish this by following a forward evolution with its inverse~\cite{Rahman2022}, and related corrections have been used in $\Ztwo$ simulations~\cite{Charles2024}. For a set $A$ of sites, let $m_A^{\rm phys}$ and $m_A^{\rm ref}$ be the measured physics and reference correlators, and let $r_A$ be the ideal reference value. The gain $g_A$ and corrected estimate are
\begin{equation}
 g_A=\frac{m_A^{\rm ref}}{r_A},\qquad \widehat\mu_A=\frac{m_A^{\rm phys}}{g_A}.
 \label{eq:gain}
\end{equation}
For example, under multiplicative attenuation a gain of $0.4$ means that the reference retains 40 percent of its ideal signal. Dividing by this gain corrects the physics correlator when the two circuits have the same attenuation. Our extension uses symmetry to combine several copies of the same ideal observable before taking the ratio, with a separate gain for each two-spin or four-spin term.

We use both spatial symmetry and a global spin flip to identify equivalent copies. The reflections $x\mapsto8-x$ and $y\mapsto6-y$ preserve the Hamiltonian, the flux-free preparation and the central loop. For the string preparation, the applicable spatial reflection is $y\mapsto6-y$. Acting with the allowed reflections on $A$ produces a set of equivalent supports, denoted by $\mathcal O(A)$. For the global operation, define $X_{\rm all}=\prod_p\tau_p^x$ and the complementary preparation $\ket{\bar s}=X_{\rm all}\ket{s}$. The Hamiltonian commutes with $X_{\rm all}$, as does every even-spin correlator. The correlators in Eq.~\eqref{eq:expanded} all have even order, so the two preparations carry the same ideal flux throughout their evolution.

To specify the pooling, let $\zeta_A^{(s)}=\bra{s}Z_A\ket{s}=\pm1$ be the initial correlator and $\phi_A$ the known factor by which the ideal reference changes its magnitude. Its ideal reference value is then $r_A^{(s)}=\zeta_A^{(s)}\phi_A$. We write $\mathcal P$ for the set of preparations included in the estimate. With equal shot numbers, the pooled physics value $P_A$, pooled gain $G_A$ and corrected estimate are
\begin{align}
 P_A&=\frac{1}{|\mathcal P|\,|\mathcal O(A)|}
 \sum_{s\in\mathcal P}\sum_{B\in\mathcal O(A)}m_{s,B}^{\rm phys},\label{eq:poolphysics}\\
 G_A&=\frac{1}{|\mathcal P|\,|\mathcal O(A)|}
 \sum_{s\in\mathcal P}\sum_{B\in\mathcal O(A)}
 \frac{m_{s,B}^{\rm ref}}{\zeta_B^{(s)}\phi_B},
 \qquad\widehat\mu_A=\frac{P_A}{G_A}.
 \label{eq:poolgain}
\end{align}
The physics values and the signed, normalized reference values are averaged separately before their ratio is taken. To see why, suppose each copy has its own gain and that its reference measures the same gain as its physics circuit. The numerator is then the common ideal value multiplied by the average gain, while the denominator is that average gain. Their ratio returns the ideal value even when the gains vary among copies. This is the assumption underlying Eq.~\eqref{eq:main_odr} in the main text.

In the loop quench, $\mathcal P$ contains one preparation, either $V$ or $L$, and the complementary-state echo is retained as a separate comparison. In the string quench and ramp, $\mathcal P=\{s,\bar s\}$. The string reflection maps each link on the middle row $y=3$ to itself, so for these cut links the pooling uses the two preparations. In the vacuum, the reflection in $x$ also pairs links of the cut. Table~\ref{tab:references} summarizes the pooling used for each data set.

\heading{References at constant coupling}
At constant $K$, write $U$ for one step. For even depth $n=2h$, the reference applies $h$ forward steps followed by their exact inverse, with the gate order reversed and the angles negated. In the ideal circuit this gives
\begin{equation}
 E_{2h}=(U^h)^\dagger U^h=I,
 \qquad r_A=\zeta_A.
 \label{eq:evenecho}
\end{equation}
The reference contains the same $2h$ gate blocks as the physics circuit. For the string quench at odd depth $n=2h+1$, we use $h+1$ steps forwards and $h$ steps back. This leaves one ideal step,
\begin{equation}
 E_{2h+1}=(U^h)^\dagger U^{h+1}=U,
 \qquad r_A=\zeta_A\bigl[\cos(2K\Delta t)\bigr]^{|A|},
 \label{eq:oddecho}
\end{equation}
where $|A|$ is the number of spins in the correlator. The pair rotations in the remaining step commute with $Z_A$, while each spin rotation contributes one cosine to the initial correlator.

For the loop quench, echoes were run at even depths. At odd depths we interpolate the logarithm of the gain. Writing $n_j$ for the even depths and $\omega_j(n)$ for interpolation weights gives
\begin{equation}
\begin{aligned}
G_A(n)&=\exp\!\left[\sum_j\omega_j(n)\log G_A(n_j)\right],\\
\omega_j(n)&=\prod_{k\ne j}\frac{n-n_k}{n_j-n_k}.
\end{aligned}
 \label{eq:loggain}
\end{equation}
At $n=3,5,\ldots,19$ we use the two neighbouring even depths with weights $1/2$, giving their geometric mean. At $n=1$ we extrapolate from depths 2 and 4 with weights $3/2$ and $-1/2$.

For individual links in the string quench, the odd-depth one-step reference of Eq.~\eqref{eq:oddecho} is used when its gain lies at least ten standard errors from zero. Otherwise we use Eq.~\eqref{eq:loggain} with the nearest four positive even-depth gains, or two when only two are available. Each anchor must lie at least five standard errors from zero, and pooling is performed before taking logarithms. The string total-flux analysis uses the directly measured odd-depth reference at every odd depth.

\heading{References for the ramp}
During a ramp the changing coupling gives a different spin-rotation angle at each step. To construct the references at $n=2h$ or $2h+1$, we pair successive couplings as $\bar K_j=(K_{2j-1}+K_{2j})/2$ for $j=1,\ldots,h$, and write $\mathcal U_h=U(\bar K_h)\cdots U(\bar K_1)$. The even- and odd-depth reference circuits are
\begin{align}
 E_{2h}&=\mathcal U_h^\dagger\,\mathcal U_h=I,\label{eq:rampeven}\\
 E_{2h+1}&=\mathcal U_h^\dagger\,\mathcal U_h\,U(K_n)=U(K_n).
 \label{eq:rampodd}
\end{align}
For odd depth, $U(K_n)$ is applied first. At depth 5, for example, the forward couplings are $K_5$, $\bar K_1$, $\bar K_2$, followed by the inverse steps with $\bar K_2$, $\bar K_1$. Pairing preserves the number of gate blocks, the pair-rotation angles and the sum of the magnitudes of the spin-rotation angles of the physics circuit. The ideal reference value is $\zeta_A$ at even depth and $\zeta_A[\cos(2K_n\Delta t)]^{|A|}$ at odd depth. We checked these values by exact calculations on small lattices and measured a separate reference at every ramp depth.

\begin{table*}[t]\centering\small
\begin{tabular}{p{32mm}p{38mm}p{90mm}}
\toprule
Data set & What is pooled & Reference\\\midrule
Loop quench. Flux, shells, loop counts & Two reflections. One preparation & Echo at even depth, Eq.~\eqref{eq:evenecho}. Geometric mean of neighbouring echoes at odd depth, Eq.~\eqref{eq:loggain}. The complementary-state echo is a separate comparison.\\
String quench. Total flux & Vertical reflection. $S$ and $\bar S$ & Echo at even depth, one-step reference at odd depth, Eq.~\eqref{eq:oddecho}. Plotted points have every gain at least $0.05$.\\
String quench. Flux on the cut & Vertical reflection. $S$ and $\bar S$ & Echo at even depth. One-step reference at odd depth if at least ten standard errors from zero, otherwise interpolated even-depth gains.\\
Ramp. Flux on the cut & Allowed reflections. Both preparations of each state & Paired-coupling references at every depth, Eqs.~\eqref{eq:rampeven} and \eqref{eq:rampodd}.\\\bottomrule
\end{tabular}
\caption{How the pooled correction of Eqs.~\eqref{eq:poolphysics} and \eqref{eq:poolgain} was applied to each data set.}\label{tab:references}
\end{table*}

\heading{Reference-resolution criteria}
Let $\sigma_{G_A}$ be the standard error of the pooled gain. We call a correlator \emph{resolved} when $G_A$ is positive and $G_A/\sigma_{G_A}\ge5$. The same requirement applies to gains used as interpolation anchors. For the ramp we also require $G_A\ge0.05$, together with ten standard errors at odd depths. Gains below $0.1$ are regarded as marginal.

An unresolved correlator leaves a bounded contribution to an observable. For an observable linear in the correlators, write $Q=c_0+\sum_Ac_A\mu_A$ and let $\mathcal R$ and $\mathcal U$ contain its resolved and unresolved terms. We define
\begin{equation}
 Q_{\mathcal R}=c_0+\sum_{A\in\mathcal R}c_A\widehat\mu_A,
 \qquad \beta_Q=\sum_{A\in\mathcal U}|c_A|.
 \label{eq:unresolved}
\end{equation}
Since every correlator lies between $-1$ and $1$, the unresolved part of $Q$ lies between $-\beta_Q$ and $\beta_Q$. We keep this bound separate from the statistical error. All loop counts displayed here have $\beta_Q=0$, and a link with an unresolved reference is left blank.

\heading{Gate-folding diagnostics}
To examine sensitivity to noise, we also ran circuits containing additional gates with the same ideal action, following the idea of zero-noise extrapolation~\cite{Temme2017,Cai2023}. In one of the four layers of each step, $R_{zz}$ is replaced by $R_{zz}R_{zz}^\dagger R_{zz}$. This multiplies the number of two-qubit gates by $\lambda=1.5$ and gives $12n$ layers. The selected layer changes between rounds and is mirrored in the inverse part of an echo. We ran these circuits for the string quench at $K/\Gamma=1,3,10$ and $n=4,8,12$, and for the ramp at $K_f/\Gamma=1,1.5,2$ and $n=8,12$. For an observable $Q$, the diagnostic $2|\widehat Q(\lambda{=}1)-\widehat Q(\lambda{=}1.5)|$ is the shift produced by a linear extrapolation to zero noise. The plotted values use the corrected estimates at the original gate count.

\heading{Shot noise}
For shot-noise propagation, collect the measured correlators entering an estimate in a vector $\mathbf m$. Its covariance $C_{\mathbf m}$ is built from Eq.~\eqref{eq:paritycov} for values from the same circuit, with zero covariance between circuits. Let $\mathbf q(\mathbf m)$ be the vector of final estimates and $J_{ij}=\partial q_i/\partial m_j$ its Jacobian. To first order, the covariance of the estimates is
\begin{equation}
 C_{\rm shot}=J\,C_{\mathbf m}J^{\mathsf T}.
 \label{eq:propagate}
\end{equation}
The derivatives needed for the ratio and for an interpolated gain are
\begin{equation}
\begin{aligned}
 \frac{\partial\widehat\mu_A}{\partial P_A}&=\frac1{G_A},&
 \frac{\partial\widehat\mu_A}{\partial G_A}&=-\frac{P_A}{G_A^2},\\
 \frac{\partial G_A(n)}{\partial G_A(n_j)}
 &=\omega_j(n)\frac{G_A(n)}{G_A(n_j)}.
\end{aligned}
 \label{eq:derivatives}
\end{equation}
Estimates that share shots or share a reference are correlated, and this formula keeps those correlations.

\heading{Scatter between rounds and between copies}
The uncertainty model also incorporates scatter between rounds and diagnostics based on the reference circuits. We give the prescription for each data set below. The resulting scales are compared with the classical residuals in Appendix~\ref{sec:clock}.

\emph{Loop counts.} Let $Q_r$ be the estimate from round $r$ of $N_{\rm r}=5$ rounds, $\bar Q$ their mean and $\sigma_{\rm shot}$ the shot-noise error of the full estimate. Let $X_Q^2$ measure the scatter between rounds in units of shot variance. The statistical scale $\sigma_{\rm stat}$ is then
\begin{equation}
\begin{aligned}
 X_Q^2&=\frac{\sum_r(Q_r-\bar Q)^2}{N_{\rm r}\sigma_{\rm shot}^2},\\
 \sigma_{\rm stat}&=\sigma_{\rm shot}\max\!\left(1,\sqrt{\frac{X_Q^2}{N_{\rm r}-1}}\right).
\end{aligned}
 \label{eq:drift}
\end{equation}
A symmetry term $\sigma_{\rm symmetry}$ is the standard deviation of the symmetric copies of a local pattern, each corrected on its own. A pattern with a single spatial copy uses the median spread of the same kind of pattern elsewhere. A reference term $\sigma_{\rm reference}$ is half the difference between the results obtained with the echo of $s$ and with the echo of $\bar s$. The plotted bar is
\begin{equation}
 \sigma_{\rm available}^2=\sigma_{\rm stat}^2+
 \sigma_{\rm symmetry}^2+\sigma_{\rm reference}^2,
 \label{eq:available}
\end{equation}
using whichever terms could be computed. All three exist through step 8 for $V$ and step 6 for $L$. Contributions from different spatial orbits are added in quadrature. If a single round has an unresolved reference of its own, the largest enlargement factor among its reference anchors is used.

\emph{Loop-quench flux, shells and moments.} The bar is the larger of the shot-noise error and the round-to-round error $[\sum_r\Delta_r^2/(N_{\rm r}(N_{\rm r}-1))]^{1/2}$, where $\Delta_r$ is the first-order shift of the estimate in round $r$. For $R^2$ the same is done for the correlated pair $(M_2,\Delta F)$ before the ratio is taken.

\emph{String quench, total flux.} The bar is the standard deviation of the five round estimates.

\emph{String quench, links of the cut.} Equation~\eqref{eq:drift} is used with the full pooled estimate in place of $\bar Q$. The reference term is $|\widehat e_S-\widehat e_{\bar S}|/2$, with each preparation corrected by its own reference. Each cut link lies in a single-element spatial orbit, so its symmetry term is estimated from other links. It is the median half-difference between the 24 mirror pairs of horizontal links away from the middle row, at the same coupling and depth. The three terms are combined as in Eq.~\eqref{eq:available}. For $w_{\rm full}^2$ the single-link bars are combined linearly with weights $|\partial w_{\rm full}^2/\partial e_d|$, an upper estimate obtained from the single-link uncertainty scales.

\heading{Joint covariance of the ramp profiles}
For the ramp, the eight string-state values and eight vacuum values on the cut are collected into one 16-component vector $\mathbf f$. This retains their correlations when the excess profile is formed. Let $\mathbf f_r$ be the estimate in round $r$, and $C_{\rm between}$ the sample covariance of the $\mathbf f_r$ divided by $N_{\rm r}$. For a symmetric matrix $M$, define $[M]_+$ by setting its negative eigenvalues to zero. The statistical covariance is
\begin{equation}
 C_{\rm stat}=C_{\rm shot}+[C_{\rm between}-C_{\rm shot}]_+,
 \label{eq:rampcov}
\end{equation}
This prescription adds the part of the round-to-round scatter that exceeds shot noise, using all five rounds whenever they are complete.

We add two further diagnostic scales for each orbit. Let $m_j^{\rm phys}$ be the uncorrected physics values of its individual copies, $G_s$ and $G_{\bar s}$ the gains from the references of the two preparations, and $P$ and $G$ the pooled values. In flux units these scales are
\begin{equation}
\begin{aligned}
 u_{\rm sym}&=\frac{\max_jm_j^{\rm phys}-\min_jm_j^{\rm phys}}{4G},\\
 u_{\rm ref}&=\frac{|P/G_s-P/G_{\bar s}|}{4}.
\end{aligned}
 \label{eq:rampdiagnostics}
\end{equation}
The squares of these scales are added to Eq.~\eqref{eq:rampcov} as contributions shared by links in one orbit and independent between orbits. This defines the covariance $C_f$ used for the ramp bars. Both diagnostics compare copies or preparations \emph{before} their individual gains are divided out. They are therefore sensitive to differences in gain between qubits and preparations, which the pooled ratio in Eq.~\eqref{eq:poolgain} is constructed to accommodate. Appendix~\ref{sec:clock} discusses their relation to the observed residuals.

For any linear combination $\Lambda\mathbf f$, the covariance is $\Lambda C_f\Lambda^{\mathsf T}$. The excess profile uses $\Lambda=(I_8,-I_8)$, where $I_8$ is the $8\times8$ identity, while a total over the cut uses a row of ones.

\heading{Widths and their intervals}
For any profile $f_d$ on the cut, either $e_d^{(S)}$ or $\delta e_d$, define
\begin{equation}
\begin{aligned}
 N_f&=\sum_df_d,&M_f&=\sum_dd^2f_d,\\
 W_f&=\frac{M_f}{N_f},&w_f&=\sqrt{W_f}.
\end{aligned}
 \label{eq:widthgeneral}
\end{equation}
Equations~\eqref{eq:fullwidth} and \eqref{eq:excess} are the two cases. Distances are measured from the original string position. First-order errors follow from $\partial W_f/\partial f_d=(d^2-W_f)/N_f$.

For the ramp widths, we constructed candidate intervals from $3{,}000$ Gaussian samples of $\mathbf f$ with covariance $C_f$. We report an interval when $N_f$ is positive by five standard errors, every profile value lies within three bars of a nonnegative value, $M_f\ge0$, and at least 95 percent of the samples give a real width. The interval would then contain the central 68 percent of the samples. For the present ramp estimates we give central values wherever $N_f>0$ and $M_f\ge0$. Their samples fall outside the stated interval criteria, so the captions identify these widths as diagnostics.

For the seeded loop, $M_2$ and $R^2$ of Eq.~\eqref{eq:radial} are treated in the same way with weights $|\mathbf r_\ell-\mathbf r_0|^2$, and $R^2$ is plotted only where $|\Delta F|$ exceeds three of its standard errors.

\heading{Data and code}
The package that accompanies this manuscript holds the numerical tables behind every figure, the plotting code, the classical convergence records, and the acquisition and analysis scripts. An atlas shows the flux profile of the quenched string at every step and coupling, all shell profiles of the seeded loop and the intermediate ramp profiles. The bibliography is a separate BibTeX file, with a record of how each entry was verified. 

We plan to release \texttt{TeTo} as open-source software so that others can repeat and extend the PEPS calculations described in Sec.~\ref{sec:teto}.
\section{Complete profiles and comparison checks}\label{sec:additional}
\subsection{The localized-loop response}
The localized-loop and vacuum preparations evolve under the same quench. To follow the additional flux introduced by the seed, we take the differences
\begin{equation}
\begin{aligned}
 \Delta N_{\rm elem}(t)&=N_{\rm elem}^{(L)}(t)-N_{\rm elem}^{(V)}(t),\\
 \Delta F(t)&=F_L(t)-F_V(t).
\end{aligned}
 \label{eq:loopdifferences}
\end{equation}
At the initial time these differences are one elementary loop and four units of flux. For a link with midpoint $\mathbf r_\ell$, let $\mathbf r_0$ be the seed centre and $\Delta e_\ell=e_\ell^{(L)}-e_\ell^{(V)}$ the excess flux. We collect links at distance $r$ from the centre into the set $\Omega_r$. The shell average, spatial second moment and normalized second moment are
\begin{align}
 \overline{\Delta e}(r,t)&=\frac1{|\Omega_r|}\sum_{\ell\in\Omega_r}\Delta e_\ell(t),\nonumber\\
 M_2(t)&=\sum_\ell|\mathbf r_\ell-\mathbf r_0|^2\Delta e_\ell(t),
 \qquad R^2(t)=\frac{M_2(t)}{\Delta F(t)}.
 \label{eq:radial}
\end{align}
Initially, the four-link loop gives $M_2=a^2$ and $R^2=a^2/4$. Because the excess profile is a difference between two distributions, individual entries can have either sign. Interpreting $R^2$ as a spatial radius therefore requires a positive and well-resolved excess.

\fig{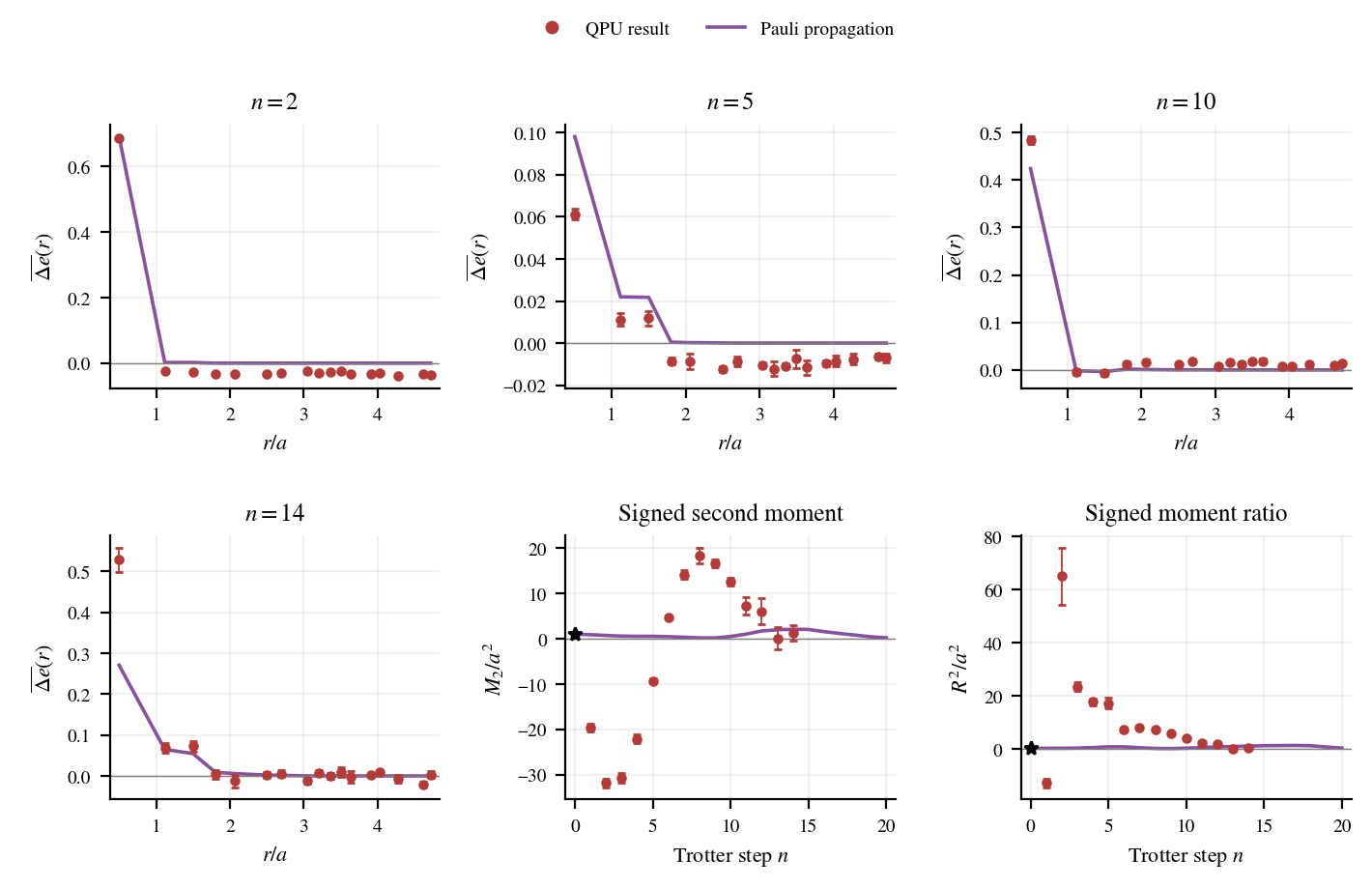}{117mm}{Spatial evolution of the seeded-loop excess. The first four panels show the excess flux per link, $\overline{\Delta e}(r)$ of Eq.~\eqref{eq:radial}, averaged over links at distance $r$ from the seed at steps 2, 5, 10 and 14. The last two panels give the second moment $M_2$ and the ratio $R^2=M_2/\Delta F$, shown where $|\Delta F|$ exceeds three standard errors. Curves are PP for the same circuit. The bars combine round-to-round scatter with shot noise, including correlations between links measured in the same shots. Small offsets on distant links dominate the QPU moments, as discussed in the text.}

The sign of $\Delta F$ records which preparation carries more total flux. At step 2 the four seeded links together carry an excess of $2.74$ flux units on the QPU and $2.76$ in PP. The other 106 links contribute $-3.23$ and $0.03$, respectively. Their contribution reverses the sign of the measured total difference even though the local response at the seed agrees with PP. The QPU difference is negative from steps 2 to 5, while PP gives a positive excess throughout this interval. The distance weights in $M_2$ further amplify the offsets on the more distant links.

\subsection{String totals, contrast and full-profile moments}
The total flux of the string preparation is compared across all couplings in Fig.~\ref{fig04_string_total}, connecting the weak-field response to the oscillatory regime. In the main text, transverse profiles distinguish this global flux production from the persistence of the initial string.
\fig{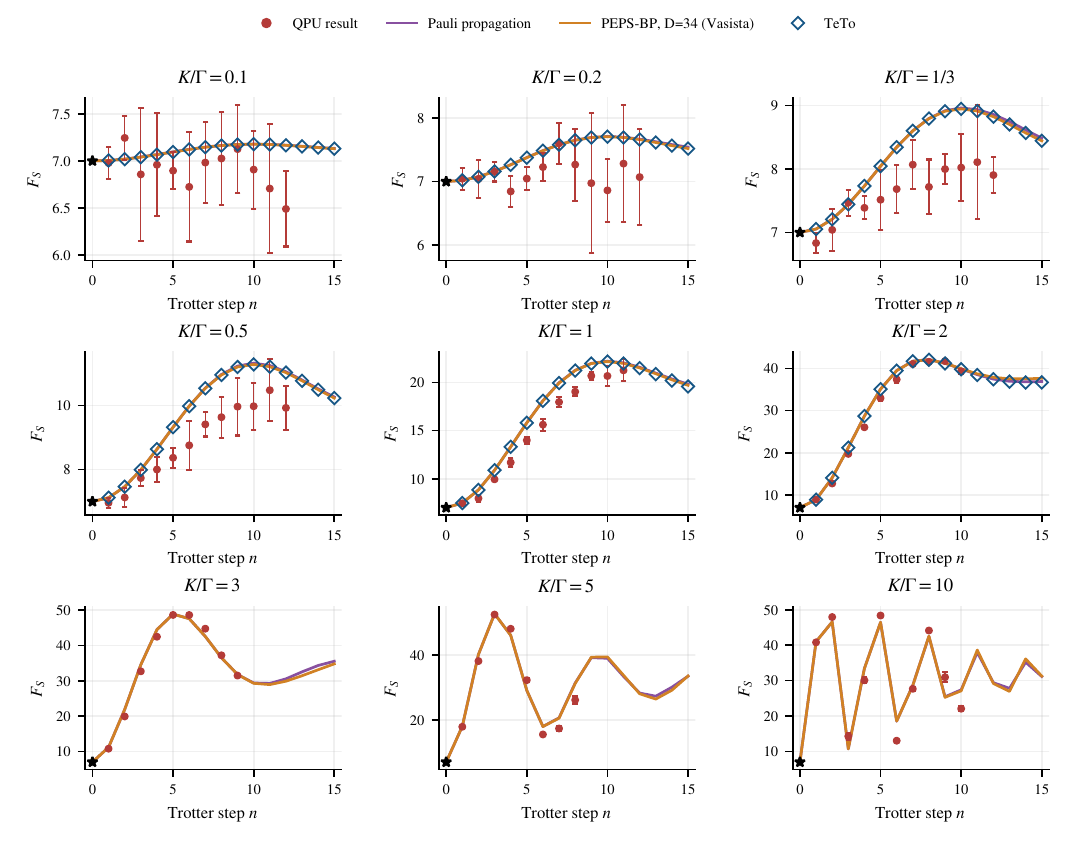}{153mm}{Total flux $F_S$ of the string preparation, defined in Eq.~\eqref{eq:flux}, after quenches to nine couplings with $\Gamma\Delta t=0.05$. The initial value is 7. Curves show PP and PEPS-BP at $D=34$, and QPU bars give the standard deviation of the five round estimates. The open blue diamonds show the converged TeTo results for the six string quenches from \(K/\Gamma=0.1\) to \(2\), with \((D,\chi)=(6,72)\) for the first five couplings and \((8,96)\) at \(K/\Gamma=2\). The QPU bars are larger than the standard error of their mean. Step 1 provides an exact reconstruction check.}

The averages shown in Fig.~\ref{fig05b_string_crossover} are listed in Table~\ref{tab:persistence}. For each coupling, the QPU, PP and independent-spin results use the same time window.
\begin{table*}[t]\centering\small
\begin{tabular}{c@{\qquad}cc@{\qquad}ccc}
\toprule
 &\multicolumn{2}{c}{Loss ratio $\rho$}&\multicolumn{3}{c}{Contrast $\kappa$}\\
$K/\Gamma$ &QPU&PP&QPU&PP&Independent-spin evolution\\\midrule
$0.5$ &$0.47\pm0.16$&0.77&$0.951\pm0.032$&0.919&0.864\\
$1$ &$0.73\pm0.08$&0.89&$0.754\pm0.044$&0.703&0.569\\
$2$ &$1.18\pm0.08$&1.28&$0.331\pm0.057$&0.277&0.326\\
$3$ &$1.42\pm0.11$&1.59&$0.361\pm0.058$&0.299&0.512\\
$5$ &$1.27\pm0.14$&1.48&$0.396\pm0.087$&0.301&0.450\\
$10$ &$1.34\pm0.07$&1.51&$0.389\pm0.052$&0.354&0.493\\\bottomrule
\end{tabular}
\caption{The string link compared with independent-spin evolution, Eq.~\eqref{eq:persistence}. For every entry we average from step 2 through step 12. The QPU bars combine the single-link bars of Fig.~\ref{fig05_string_memory_width} over the steps as if they were fully correlated from step to step. For $\kappa$ the bar of the string link and the mean bar of the other seven links are added. They are upper combinations of the quoted single-link uncertainty scales. Appendix~\ref{sec:clock} separately describes systematic residuals.}\label{tab:persistence}
\end{table*}

To see when the loss of flux from the string overtakes that of the independent spins, we repeated the average at $K/\Gamma=1$ and 2, varying the last step from 8 to 15. For the weaker quench we find $\rho<1$ throughout this comparison. At $K/\Gamma=2$, an average through step 8 still gives $\rho=0.92\pm0.03$. As more of the evolution enters the average, the independent spins bring flux back to the central link while the interacting string has a weaker revival. For an average through step 11 even the lower edge of the quoted bar lies above one, and using the full record through step 15 gives $\rho=1.51\pm0.17$. The difference in spatial contrast is already apparent in the shorter averages, with the central link retaining less contrast at $K/\Gamma=2$ for every final step we tested.

To characterize the distribution of all flux on the cut, including its background contribution, we define the full-profile second moment
\begin{equation}
 w_{\rm full}^2=\frac{\sum_dd^2e_d^{(S)}}{\sum_de_d^{(S)}},
 \label{eq:fullwidth}
\end{equation}
The eight distances extend from $-3a$ to $4a$, giving $w_{\rm full}^2=5.5a^2$ for a flat profile. Figure~\ref{fig11_string_moments} compares this quantity at every measured coupling and time. Unlike $w_{\rm full}$, the excess width of Eq.~\eqref{eq:excess} uses the vacuum-subtracted profile.
\fig{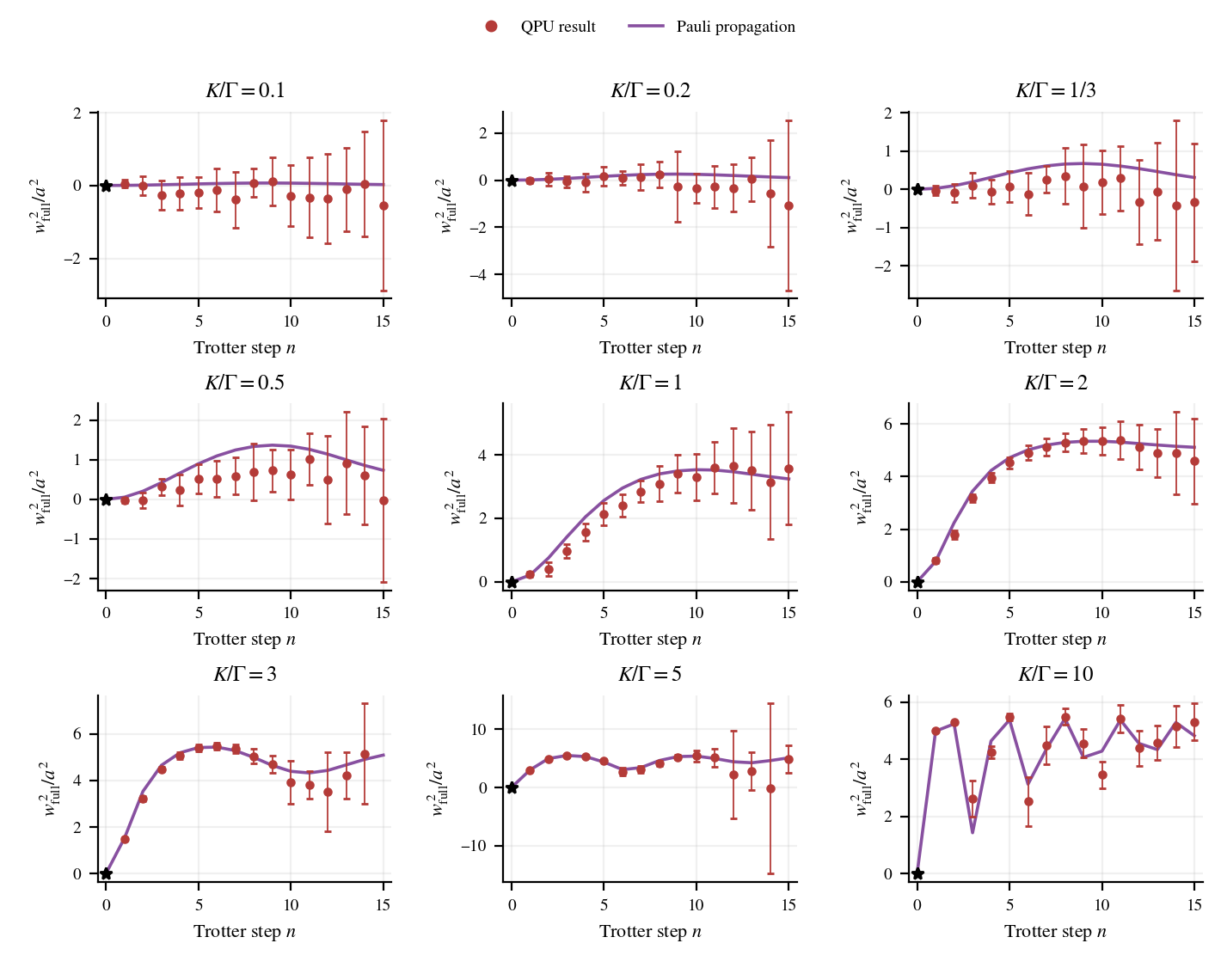}{150mm}{Mean squared distance $w_{\rm full}^2$ of all flux on the eight-link cut, defined in Eq.~\eqref{eq:fullwidth}. A flat profile gives $5.5a^2$. Curves are PP and points are corrected QPU values. The bars combine single-link errors linearly using derivative weights. Negative corrected moments are retained and reflect uncertainty in the reconstructed profile.}

\subsection{Choice of string-profile snapshots}
For Fig.~\ref{fig06_string_profiles}, we selected steps 5 and 11 for every coupling and every link. The first shows the early profile, while the second gives a complete later snapshot before the pronounced increase in discrepancy at step 12. We made this choice after inspecting the saved QPU and classical data. For the time averages in Fig.~\ref{fig05b_string_crossover}, we use the common interval set by the QPU reference measurements as described in Sec.~\ref{sec:stringquench}.

To describe the comparison, let $\mathcal V_n$ contain the available coupling-link pairs at step $n$, with $M_n$ entries. If $\widehat e$ is the corrected QPU flux and $e^{\rm PP}$ the stored PP result, their root-mean-square difference is
\begin{equation}
 D_n=\left[\frac{1}{M_n}\sum_{(K,d)\in\mathcal V_n}
 \left(\widehat e_{K,d,n}-e^{\rm PP}_{K,d,n}\right)^2\right]^{1/2}.
 \label{eq:selectionmetric}
\end{equation}
Table~\ref{tab:snapshots} lists the discrepancy on the available pairs and on a common set of 70 pairs. Step 10 has a smaller discrepancy, while step 11 extends the comparison to a later time. The central-link PP checks also support step 11 more strongly than steps 14 and 15. The later profiles remain available in Figs.~\ref{fig12_string_profiles_12_13} and \ref{fig13_string_profiles_14_15}. The discrepancy includes both hardware and classical truncation effects.
\begin{table}[t]\centering
\caption{Common late-step profile comparison across all nine couplings. The final column uses the same 70 coupling-link pairs at every step, excluding the two unavailable entries at step 15.}\label{tab:snapshots}
\begin{tabular}{rrrr}
\toprule
Step & Available & $D_n$ & Common 70\\\midrule
10 & 72 & 0.038 & 0.038\\
11 & 72 & 0.050 & 0.050\\
12 & 72 & 0.100 & 0.098\\
13 & 72 & 0.086 & 0.086\\
14 & 72 & 0.123 & 0.118\\
15 & 70 & 0.080 & 0.080\\
\bottomrule
\end{tabular}
\end{table}
\fig{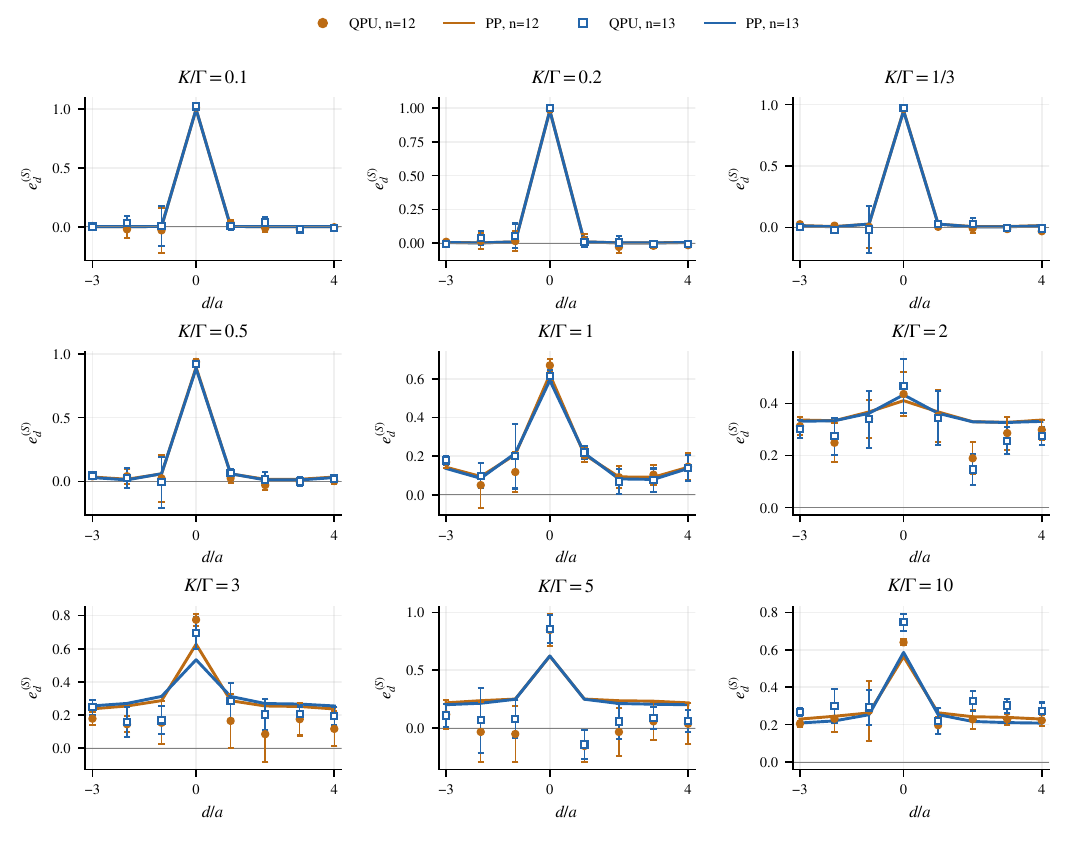}{150mm}{String-quench profiles at steps 12 and 13 for every coupling. Orange circles and blue open squares denote the two times, and curves are PP for the same circuits. The original uncertainty bars are retained. The main comparison uses steps 5 and 11.}
\fig{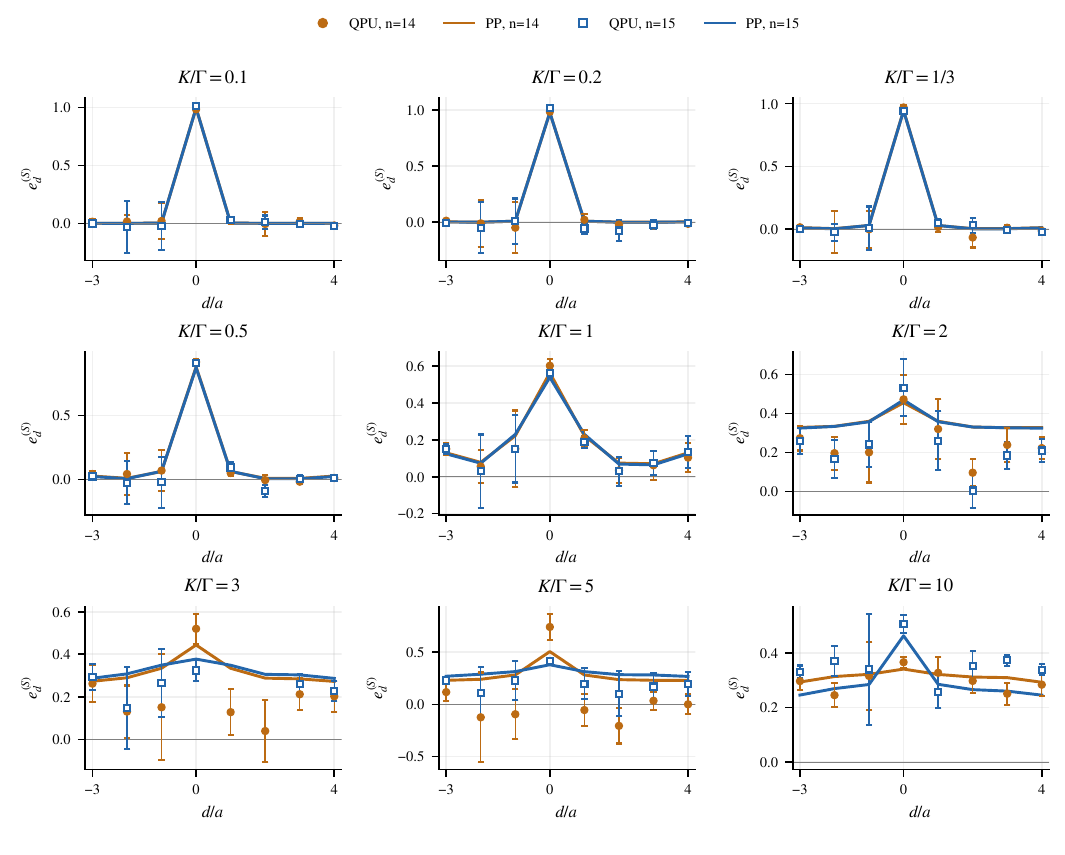}{150mm}{String-quench profiles at steps 14 and 15 for every coupling, with marker and line conventions as in Fig.~\ref{fig12_string_profiles_12_13}. Two links at $K/\Gamma=3$, step 15, have unresolved QPU estimates and are absent from the plot and the available-pair metric. The PP truncation checks show increased sensitivity at these later steps.}

\subsection{Ramp profiles and width diagnostics}
The endpoint values for the ramp are collected in Table~\ref{tab:ramp}. Figures~\ref{fig08_ramp_profiles} and \ref{fig08b_ramp_profiles} show the string, vacuum and excess profiles for all seven endpoints. Each reaches the same final time $\Gamma T=1.5$, whereas points at earlier steps have a different instantaneous coupling.
\begin{table*}[t]\centering\small
\begin{tabular}{c@{\quad}ccccc@{\qquad}cccc}
\toprule
 &\multicolumn{5}{c}{MPS, $\chi=256$}&\multicolumn{4}{c}{QPU}\\
$K_f/\Gamma$ &$e_0^{(S)}$&$e_0^{(V)}$&$N_{\rm str}$&$w_{\rm excess}/a$&$w_{\rm full}/a$&$e_0^{(S)}$&$N_S$&$N_{\rm str}$&$w_{\rm full}/a$\\\midrule
0.5 & 0.960 & 0.009 & 0.981 & 0.180 & 0.696 & $0.983\pm0.011$ & $1.06\pm0.31$ & $\phantom{-}1.03\pm0.89$ & $\cdot$\\
0.75 & 0.897 & 0.021 & 0.957 & 0.299 & 1.016 & $0.863\pm0.011$ & $1.10\pm0.32$ & $\phantom{-}0.90\pm0.91$ & $0.851$\\
1 & 0.797 & 0.039 & 0.919 & 0.441 & 1.307 & $0.713\pm0.015$ & $1.25\pm0.39$ & $\phantom{-}0.87\pm1.01$ & $1.342$\\
1.25 & 0.666 & 0.063 & 0.868 & 0.602 & 1.561 & $0.523\pm0.012$ & $1.22\pm0.48$ & $\phantom{-}0.48\pm1.09$ & $1.365$\\
1.5 & 0.522 & 0.093 & 0.804 & 0.778 & 1.777 & $0.364\pm0.014$ & $1.40\pm0.61$ & $\phantom{-}0.41\pm1.28$ & $1.656$\\
1.75 & 0.395 & 0.129 & 0.729 & 0.966 & 1.955 & $0.227\pm0.029$ & $1.33\pm0.83$ & $-0.04\pm1.43$ & $1.229$\\
2 & 0.311 & 0.170 & 0.648 & 1.160 & 2.095 & $0.129\pm0.048$ & $\cdot$ & $\cdot$ & $\cdot$\\
\bottomrule
\end{tabular}
\caption{The end of the ramp, step 15, on the eight links of the cut. $e_0^{(S)}$ and $e_0^{(V)}$ are the flux on the central link in the string state and in the vacuum. $N_S$ is the total flux on the cut in the string state, $N_{\rm str}$ the excess over the vacuum, and $w_{\rm excess}$, $w_{\rm full}$ the widths of Eqs.~\eqref{eq:excess} and \eqref{eq:fullwidth}. QPU widths are diagnostic central values. Their uncertainty samples fail the interval criteria of Appendix~\ref{sec:quantum}. A dot marks an entry that is undefined or depends on a link with an unresolved reference.}\label{tab:ramp}
\end{table*}
\fig{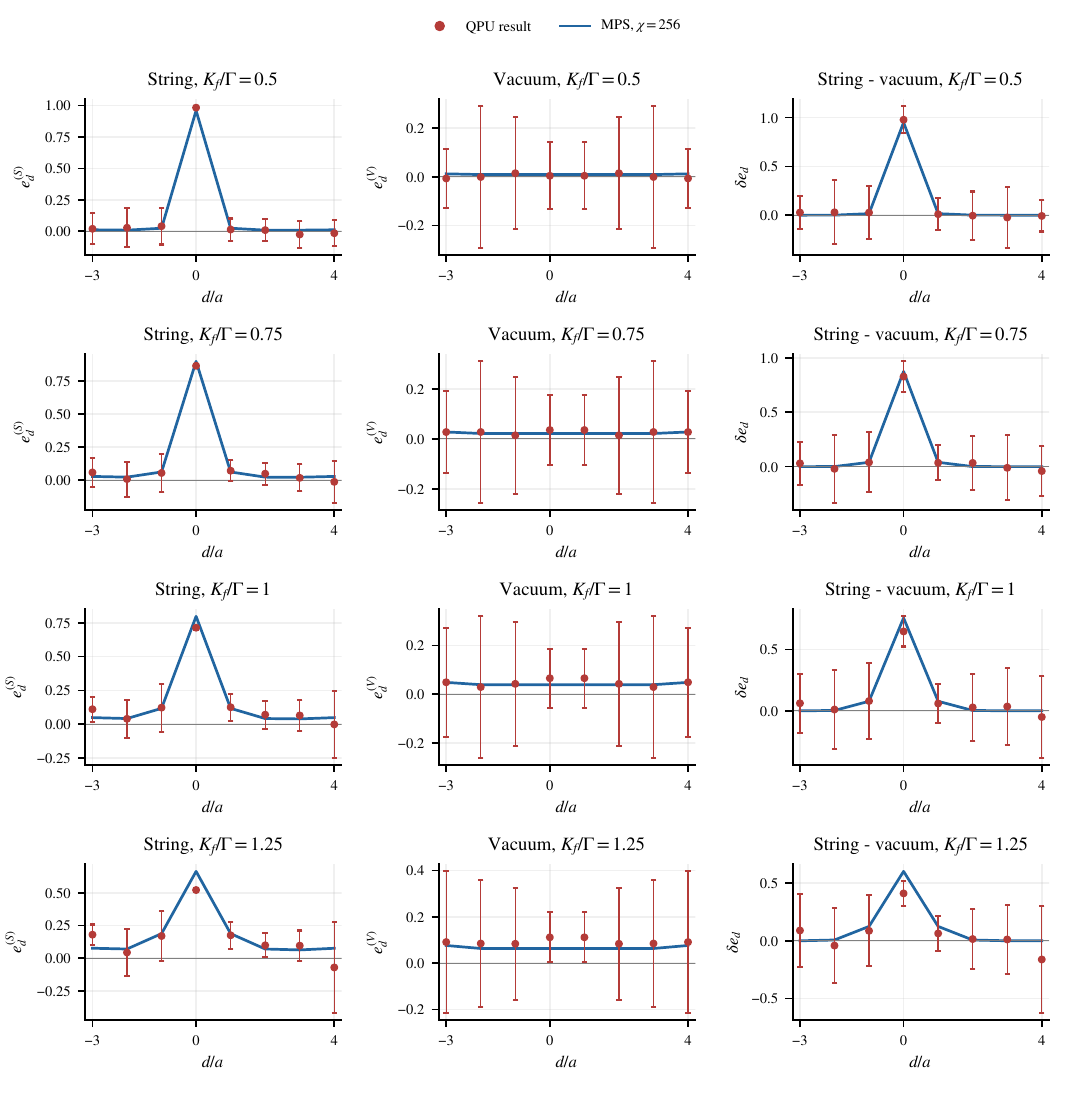}{180mm}{Ramp profiles at step 15 for $K_f/\Gamma=0.5,0.75,1,1.25$, with one coupling per row. Columns show the string state, the vacuum and their difference. Curves are MPS at $\chi=256$, and QPU bars follow the joint covariance of the sixteen profile values described in Appendix~\ref{sec:quantum}. All eight links are retained. The remaining couplings are shown in Fig.~\ref{fig08b_ramp_profiles}.}
\fig{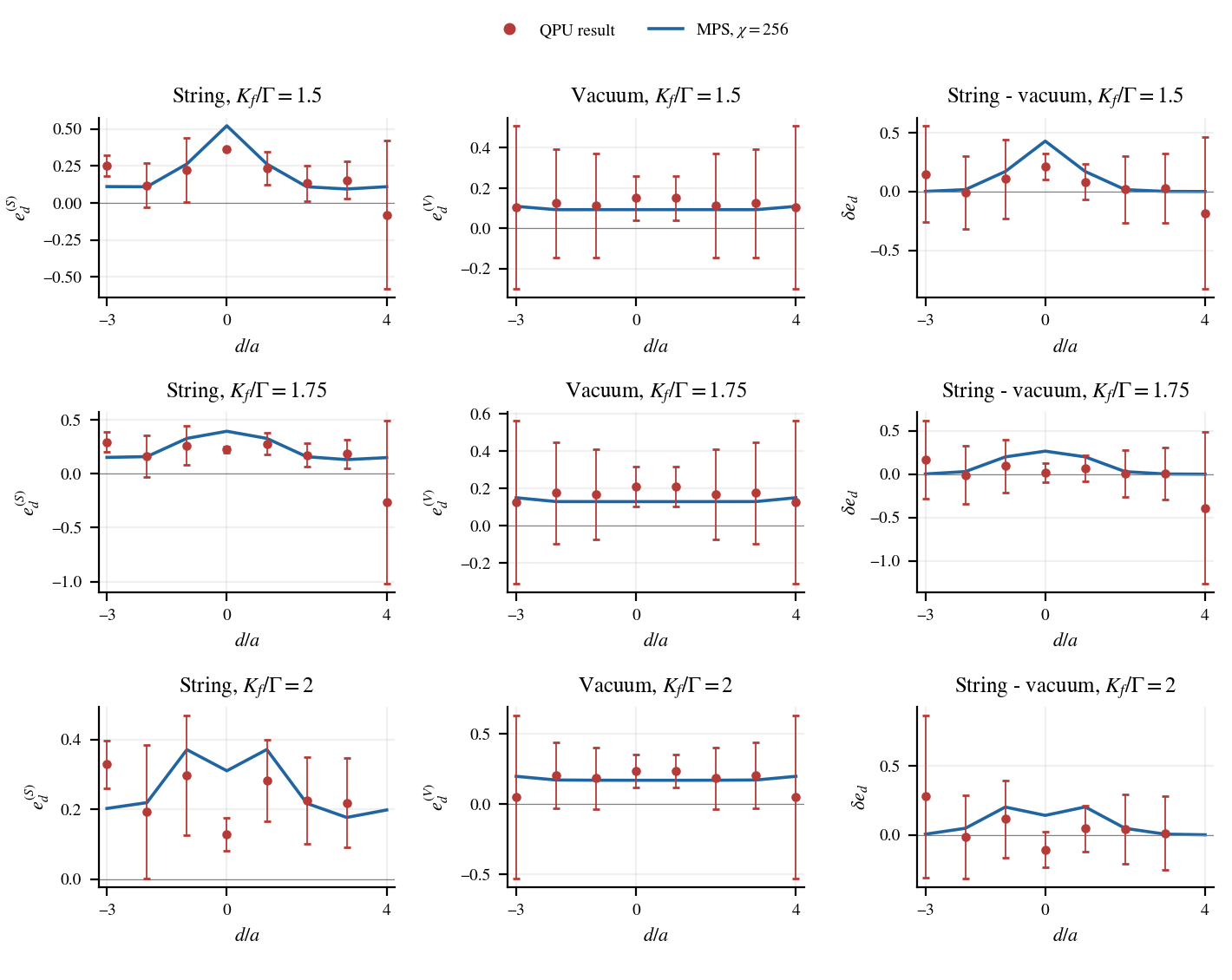}{150mm}{Continuation of Fig.~\ref{fig08_ramp_profiles} for $K_f/\Gamma=1.5,1.75,2$. Each row gives the string, vacuum and excess profiles at the original ramp endpoint, using the same curve, uncertainty and unresolved-entry conventions.}
\fig{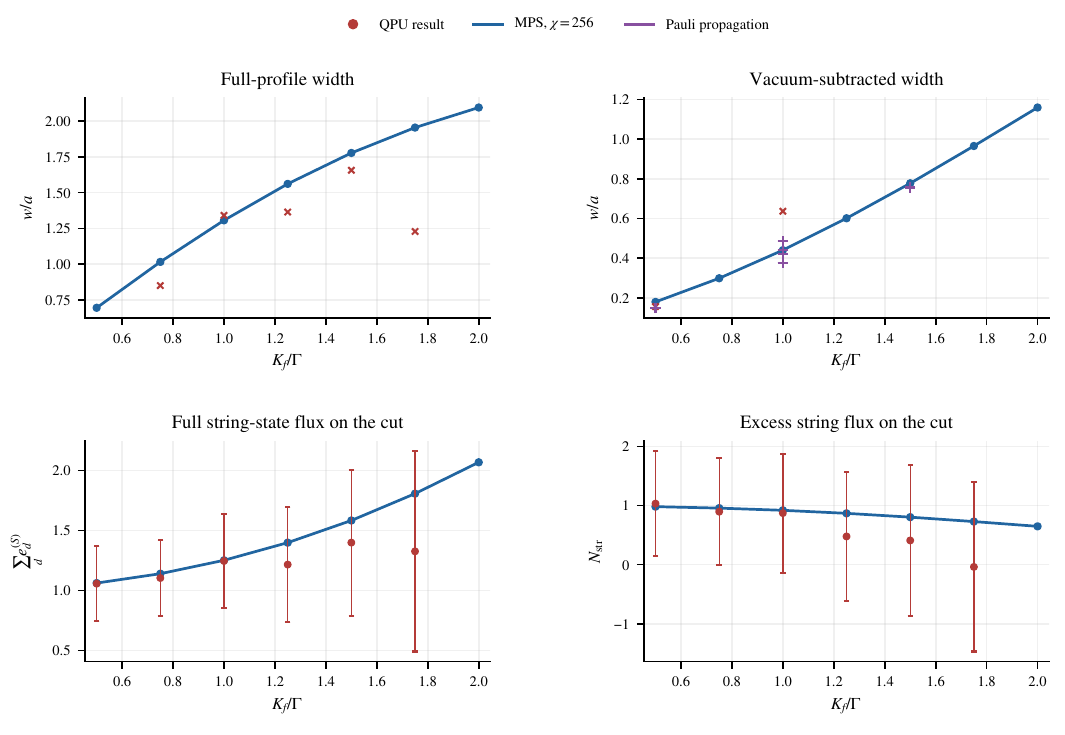}{128mm}{Widths and flux on the cut at the end of the ramp. The upper panels show the full width $w_{\rm full}$ of Eq.~\eqref{eq:fullwidth} and the excess width $w_{\rm excess}$ of Eq.~\eqref{eq:excess}. QPU widths are diagnostic central values with unresolved intervals, and only complete profiles with a positive squared width are plotted. The lower panels give the total flux $N_S$ on the cut and the excess $N_{\rm str}$ over the vacuum. Lines are MPS at $\chi=256$. PP symbols show the spread between truncation settings outside a converged comparison window.}

As $K_f$ increases, the MPS excess profile broadens smoothly. The QPU measurements follow the central-link evolution during the early part of the ramp, with larger discrepancies at later steps. For example, at $K_f/\Gamma=1.5$ the final central flux is $0.364\pm0.014$ on the QPU and $0.522$ in MPS. Table~\ref{tab:ramp} retains these endpoint values alongside the full spatial profiles.

The excess width places greater demands on the accuracy of distant links because of the factor $d^2$. At $K_f/\Gamma=1$, the MPS numerator $\sum_dd^2\delta e_d$ is $0.18a^2$. The two outermost links have weights 9 and 16, so an error of $0.01$ on each changes the numerator by $0.25a^2$. Four of the six complete QPU endpoints yield a negative excess second moment, and the other two central values fall outside the interval criteria of Appendix~\ref{sec:quantum}. Figure~\ref{fig09_ramp_width_content} therefore shows width diagnostics alongside the flux totals. The quantitative excess widths discussed in the main text refer to MPS.

In Fig.~\ref{fig10_ramp_controls} we compare two step counts at fixed duration. The MPS excess width changes from $0.441a$ to $0.449a$ at $K_f/\Gamma=1$, and from $0.778a$ to $0.795a$ at 1.5. This comparison probes the specified discretisations. A scan in the duration would separately connect the prepared state with adiabatic evolution.
\fig{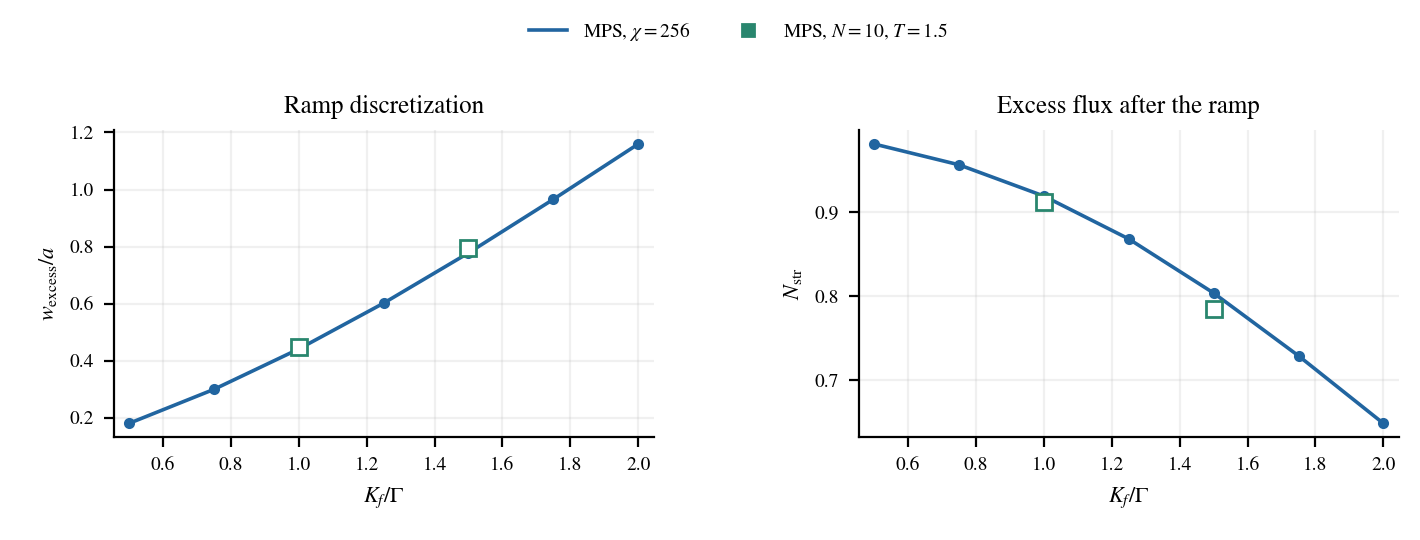}{70mm}{Classical discretisation check at fixed total time $\Gamma T=1.5$. The left panel shows the excess width $w_{\rm excess}$ and the right panel the excess flux $N_{\rm str}$. Filled symbols use fifteen steps of $\Gamma\Delta t=0.1$, while open squares use ten steps of $\Gamma\Delta t=0.15$. Both use MPS with $\chi=256$. The comparison tests discretisation at fixed duration, and a separate duration scan would test adiabatic convergence.}

\subsection{Accuracy of the reconstructed observables}\label{sec:clock}
The figures retain the symmetry-pooled correction and uncertainty model described in Appendix~\ref{sec:quantum}. For the vacuum quench, the root-mean-square discrepancy in total flux changes from $6.5$ to $0.8$ over steps 1 to 8 after correction, and from $19$ to $1.2$ over steps 9 to 12. Across the 504 string-profile values at steps 2 to 8, the corrected flux has a root-mean-square difference of $0.024$ from PP. These comparisons characterize the early-time signal recovered by the procedure.

The residuals in the string quench have a spatial pattern. Relative to PP, the central link retains excess flux while the other links acquire less. At $K/\Gamma=0.5,1,2$, this central excess averages $0.02$ to $0.04$, which can cause the loss ratio to overestimate persistence at weak coupling. The measured ratio remains above one at stronger coupling. Together, the QPU and PP results show the change of regime, while the complete profiles specify the accuracy of the comparison.

We use two one-parameter fits to describe the residuals. Writing $e^{\rm init}$ for the initial flux, the first represents a reduced change as $e^{\rm QPU}(n)\simeq e^{\rm init}+\alpha[e^{\rm PP}(n)-e^{\rm init}]$, with constant $\alpha$. The second shifts the evolution time according to $e^{\rm QPU}(n)\simeq e^{\rm PP}(\xi n)$, where $\xi$ rescales the step number. The fits in Table~\ref{tab:clock} are descriptive, and the figures retain the original corrected estimates.
\begin{table*}[t]\centering\small
\begin{tabular}{c@{\qquad}c@{\qquad}cc@{\qquad}cc}
\toprule
 & Original & \multicolumn{2}{c}{Fraction of change $\alpha$} & \multicolumn{2}{c}{Clock factor $\xi$}\\
$K/\Gamma$ & residual & $\alpha$ & residual & $\xi$ & residual\\\midrule
\multicolumn{6}{l}{\emph{String link only, steps 2 to 8}}\\
$1/3$ & 0.008 & 0.51 & 0.002 & 0.68 & 0.003\\
$0.5$ & 0.017 & 0.54 & 0.004 & 0.70 & 0.004\\
$1$ & 0.031 & 0.77 & 0.002 & 0.85 & 0.003\\
$2$ & 0.039 & 0.90 & 0.008 & 0.91 & 0.006\\\midrule
\multicolumn{6}{l}{\emph{All eight links of the cut, steps 2 to 8}}\\
$2$ & 0.024 & 0.94 & 0.016 & 0.92 & 0.011\\
$3$ & 0.019 & 0.99 & 0.018 & 0.96 & 0.013\\
$5$ & 0.038 & 0.97 & 0.037 & 0.95 & 0.022\\\bottomrule
\end{tabular}
\caption{Two descriptions of the QPU error in the string quench. ``Residual'' is the root-mean-square difference between the QPU flux and the PP curve, before fitting and after fitting $\alpha$ or $\xi$, one value per coupling. PP is interpolated between steps to evaluate it at $\xi n$. The fits describe the error. Every figure retains the original corrected data.}\label{tab:clock}
\end{table*}

At weak coupling, the early change in flux is approximately quadratic in time, giving similar results for the two descriptions. Oscillatory profiles distinguish them more clearly. The time-rescaling fit has smaller residuals for $K/\Gamma=2,3,5$. The ramp exhibits a different pattern, with late central-link values below MPS, and a single rescaling gives a poor description of its full profile. These fits summarize the deviations while leaving their microscopic origin open.

A coherent rotation error that reverses with the gates can be cancelled by an echo even though it changes the physics evolution. Reference gains therefore characterize attenuation more directly than this component of coherent error. Dividing the discrepancy by the reported bar gives a root mean square of 1.8 for the early string-quench profiles and 1.3 for the later profiles. For ramp-vacuum links the corresponding range is 0.13 to 0.24. The latter bars include diagnostics sensitive to differences between uncorrected gains, including differences accommodated by the pooled correction. The figures retain the stated uncertainty prescriptions, correlations and criteria for unresolved estimates.

\clearpage
\section{Analytical limits of flux dynamics}\label{sec:regimes}
In this appendix we develop the limiting calculations used to interpret the energy scales and reference motions in the main text. They concern continuous-time evolution under Eq.~\eqref{eq:dualH}. For the figures, we compare the QPU measurements with calculations of the discrete circuits in Appendix~\ref{sec:circuits}.

\subsection{Electric energy and a local deformation}
The electric Hamiltonian can be written directly in terms of the number of occupied internal links,
\begin{equation}
 -\Gamma\sum_{\langle pq\rangle}\tau_p^z\tau_q^z=2\Gamma\sum_{\ell=1}^{110}n_\ell-110\,\Gamma .
 \label{eq:electricenergy}
\end{equation}
To connect this electric energy with the magnetic part, define the summed plaquette expectation
\begin{equation}
 M_s(t)=\sum_{p=1}^{63}\avg{\tau_p^x}_{s,t}=\sum_{p=1}^{63}\avg{B_p}_{s,t}
 \label{eq:tilt}
\end{equation}
This expectation vanishes in each initial product state. At fixed $K$, conservation of energy then gives
\begin{equation}
 F_s(t)-F_s(0)=\frac{K}{2\Gamma}\,M_s(t).
 \label{eq:budget}
\end{equation}
Equation~\eqref{eq:budget} relates flux production to magnetic polarization. The measured $\tau^z$ bitstrings determine its electric side, while a direct measurement of $M_s$ would use a different readout basis.

At weak magnetic field, consider flipping one plaquette $p$ while its neighbours retain their initial spin values $z_q=\pm1$. Let $\mathcal N(p)$ contain the neighbours within the patch. The difference between the numbers of aligned and opposed neighbours is
\begin{equation}
 m_p=z_p\sum_{q\in\mathcal N(p)}z_q
 \label{eq:netlinks}
\end{equation}
The flip adds $m_p$ occupied internal links, with an electric cost $2\Gamma m_p$. For the vacuum, $m_p=4$ in the bulk, 3 at an edge and 2 at a corner. Beside the bulk of the straight string, $m_p=2$. A local bend of the string therefore costs half as much as creation of a bulk loop.

Keeping the unflipped and flipped configurations gives a two-level approximation. After subtracting the initial electric energy, its Hamiltonian is
\begin{equation}
 h_p=\begin{pmatrix}0&-K\\-K&2\Gamma m_p\end{pmatrix},
 \label{eq:twobytwo}
\end{equation}
The oscillation scale is $\Omega_p=\sqrt{K^2+m_p^2\Gamma^2}$. Starting from the unflipped configuration, the probability of a flip becomes
\begin{equation}
 P_p(t)=\frac{K^2}{\Omega_p^2}\,\sin^2(\Omega_pt),
 \qquad \Omega_p=\sqrt{K^2+m_p^2\Gamma^2}.
 \label{eq:twolevel}
\end{equation}
The maximum probability increases with $K$ and reaches one half at $K=|m_p|\Gamma$. A plaquette beside the string therefore becomes responsive before one in the bulk. For the vacuum and straight string, the leading flux estimate at rare flip density is
\begin{equation}
 F_s(t)\simeq F_s(0)+\sum_{p=1}^{63}m_p\,P_p(t)\qquad(K\ll\Gamma).
 \label{eq:weakflux}
\end{equation}
At weak field the change in flux is quadratic in $K$. As the population of flipped plaquettes grows, interactions between them also contribute.

For the central string link, either of its adjacent plaquettes can remove the initial flux. Both have $m_p=2$, so Eq.~\eqref{eq:twolevel} gives a leading loss $1-e_0^{(S)}(t)\simeq K^2\sin^2(2\Gamma t)/(2\Gamma^2)$ as $K/\Gamma\to0$. Over the same fixed times, the independent-spin loss is $1-e_0^{\rm free}(t)\simeq2K^2t^2$. Their ratio of time averages therefore approaches
\begin{equation}
 \rho_{\rm weak}=\frac{\avg{\sin^2(2\Gamma t)}_n}
 {4\Gamma^2\avg{t^2}_n}\simeq0.731.
 \label{eq:weaklossratio}
\end{equation}
For the eleven times used in Fig.~\ref{fig05b_string_crossover}, we evaluate both averages with $\Gamma\Delta t=0.05$ and obtain the horizontal dotted line in the left panel.

\subsection{Independent spins and the loop projector}
In the limit $\Gamma=0$, each spin evolves independently under a rotation about the $x$ axis. The time-dependent spin operator is
\begin{equation}
\begin{aligned}
 \tau_p^z(t)&=U_0^\dagger(t)\tau_p^zU_0(t)\\
 &=\tau_p^z\cos(2Kt)-\tau_p^y\sin(2Kt).
\end{aligned}
 \label{eq:precession}
\end{equation}
For a product state with initial signs $z_p$, this gives the link occupation
\begin{equation}
\begin{aligned}
 \bra{s}n_\ell(t)\ket{s}&=\frac{1-\bra{s}\tau_p^z(t)\tau_q^z(t)\ket{s}}{2}\\
 &=\frac{1-z_pz_q\cos^2(2Kt)}{2}.
\end{aligned}
 \label{eq:freegeneral}
\end{equation}
Separating links that are initially empty from those that are initially occupied yields
\begin{equation}
\begin{aligned}
 e_{\rm empty}(t)&=\frac{1-\cos^2(2Kt)}{2},\\
 e_{\rm occupied}(t)&=\frac{1+\cos^2(2Kt)}{2}.
\end{aligned}
 \label{eq:free}
\end{equation}
The contrast between these two cases is $\cos^2(2Kt)$, which vanishes and revives periodically. Summing the link occupations over the 110 internal links gives
\begin{equation}
 F_s^{\rm free}(t)=55-\bigl[55-F_s(0)\bigr]\cos^2(2Kt),
 \label{eq:freetotal}
\end{equation}
This result provides a reference for separating reversible local precession from relaxation caused by interactions.

For the vacuum, let $P_{\rm flip}=\sin^2(Kt)$ be the probability that a spin has flipped. An elementary perimeter is occupied when its central spin is opposite to all four neighbours. Independent evolution then gives
\begin{equation}
\begin{aligned}
 N_{\rm elem}=35\bigl[&P_{\rm flip}(1-P_{\rm flip})^4\\
 &+(1-P_{\rm flip})P_{\rm flip}^4\bigr].
\end{aligned}
 \label{eq:loopfree}
\end{equation}
The first term counts a flipped centre with unchanged neighbours, and the second counts the complementary pattern. This local probability evolves differently from the total number of occupied links. Their distinct early maxima motivate the paired measurements in Fig.~\ref{fig02_loop_populations_flux}.

\subsection{Interaction-induced dephasing at strong field}
For $K\gg\Gamma$, spin precession is rapid compared with the electric interaction. In the rotating frame, the interaction on a neighbouring pair takes the form
\begin{equation}
\begin{aligned}
 \tau_p^z(t)\tau_q^z(t)
 &=\tfrac12\bigl(\tau_p^z\tau_q^z+\tau_p^y\tau_q^y\bigr)\\
 &\quad+\tfrac12\bigl(\tau_p^z\tau_q^z-\tau_p^y\tau_q^y\bigr)\cos(4Kt)\\
 &\quad-\tfrac12\bigl(\tau_p^z\tau_q^y+\tau_p^y\tau_q^z\bigr)\sin(4Kt).
\end{aligned}
 \label{eq:rotating}
\end{equation}
Averaging over the rapid oscillation leaves the leading electric Hamiltonian
\begin{equation}
 \bar H_\Gamma=-\frac{\Gamma}{2}\sum_{\langle pq\rangle}\bigl(\tau_p^z\tau_q^z+\tau_p^y\tau_q^y\bigr).
 \label{eq:averaged}
\end{equation}
To this order, the conserved expectation of this Hamiltonian fixes the period-averaged total flux at
\begin{equation}
 \bar F_s=27.5+\tfrac12F_s(0),
 \label{eq:meanlevel}
\end{equation}
The period average retains half of the initial flux in addition to the uniform contribution of 27.5 internal links.

The oscillating part of Eq.~\eqref{eq:rotating} also evolves under $\bar H_\Gamma$. Denote its contribution to the flux-oscillation amplitude on link $\ell$ by $A_\ell(t)$. A second-order expansion gives
\begin{equation}
 \frac{A_\ell(t)}{A_\ell(0)}=1-\nu_\ell\,(\Gamma t)^2+\ldots,
 \label{eq:dephasing}
\end{equation}
Here $\nu_\ell$ counts neighbouring links that share a plaquette with $\ell$ and have the same initial occupation. In a uniform preparation, a bulk link has six such neighbours. The coefficient follows from the double commutator of the averaged Hamiltonian with the oscillating operator, and an exact local-matrix check over product states verifies it. The expansion identifies $1/\Gamma$ as the interaction time scale, while $1/K$ sets the rapid oscillations. A Gaussian continuation gives a short-time estimate of the envelope. For the full interacting dynamics we use the classical circuit calculations.

\subsection{Background flux and an excess profile}
The ramp compares two preparations under the same evolution. To understand why their excess flux can decrease even when the string remains within the cut, consider a factorized model. Let $p_d^{\rm path}$ be the probability that a string path crosses link $d$, independently of the background occupation. Adding electric flux modulo two gives
\begin{equation}
\begin{aligned}
 e_d^{(S)}&=e_d^{(V)}+p_d^{\rm path}\bigl(1-2e_d^{(V)}\bigr),\\
 \delta e_d&=p_d^{\rm path}\bigl(1-2e_d^{(V)}\bigr).
\end{aligned}
 \label{eq:modtwo}
\end{equation}
For a uniform background and a path that crosses the cut once, $\sum_dp_d^{\rm path}=1$ and $N_{\rm str}=1-2e^{(V)}$. The MPS endpoints in Table~\ref{tab:ramp} follow this relation closely. The same assumptions make the background factor cancel in the ratio defining $w_{\rm excess}^2$.

The full-profile width, on the other hand, retains a background contribution. Uniform vacuum flux adds $44a^2e^{(V)}$ to its numerator because $\sum_dd^2=44a^2$ on the cut. At $K_f/\Gamma=1$ this amounts to about $1.7a^2$, compared with an excess second moment of $0.18a^2$. Subtracting the evolving vacuum is therefore essential to identify the transverse structure associated with the string.

\bibliographystyle{apsrev4-2}
\bibliography{Z2_manuscript_references}
\end{document}